\pdfoutput=1

\documentclass[longauth]{aa}
\let\linenumbers\relax\AtBeginDocument{\nolinenumbers}% no line numbers in the arXiv version

\usepackage{graphicx}
\usepackage{amsmath}
\usepackage{xcolor}
\usepackage{txfonts}
\usepackage[hidelinks]{hyperref}
\IfFileExists{orcidlink.sty}{\usepackage{orcidlink}}{%
  \usepackage{tikz}\definecolor{orcidgreen}{HTML}{A6CE39}%
  \newcommand{\orcidlink}[1]{\href{https://orcid.org/##1}{\tikz[baseline=-0.55ex]{\fill[orcidgreen](0,0)circle(0.48em);\node[white,inner sep=0pt,font=\sffamily\bfseries\fontsize{4.5pt}{4.5pt}\selectfont]at(0,0){iD};}}}}
\hypersetup{pdftitle={SN 2025mqc: A Rapidly Evolving Type Ic Supernova Powered by Circumstellar Interaction and Radioactive Decay},pdfauthor={Qiang Xi et al.}}

\begin{document}

\title{SN\,2025mqc: A Rapidly Evolving Type~Ic Supernova Powered by Circumstellar Interaction and Radioactive Decay}

\author{Qiang Xi\orcidlink{0009-0004-0154-1295}\inst{1,2}\email{xiqiang23@mails.ucas.ac.cn}
        \and Ning-Chen Sun\orcidlink{0000-0002-4731-9698}\inst{1,2,3}\corrauth{sunnc@ucas.ac.cn}
        \and Ezequiel Treister\orcidlink{0000-0001-7568-6412}\inst{4}
        \and Zhen Guo\orcidlink{0000-0003-0292-4832}\inst{5,6}
        \and Franz E. Bauer\orcidlink{0000-0002-8686-8737}\inst{4}
        \and Chun Chen\orcidlink{0009-0004-4767-3146}\inst{7,8}
        \and Wenxiong Li\orcidlink{0000-0002-0096-3523}\inst{2}
        \and Xinyue Li\orcidlink{0009-0006-8493-2930}\inst{1}
        \and C\'esar Rojas-Bravo\orcidlink{0000-0002-7559-315X}\inst{1,2}
        \and Anyu Wang\orcidlink{0009-0008-0187-0020}\inst{1,2}
        \and Zi-Yang Wang\orcidlink{0000-0002-0025-0179}\inst{1,2}
        \and David Aguado\orcidlink{0000-0001-5200-3973}\inst{9,10}
        \and Ismael P\'erez-Fournon\orcidlink{0000-0002-2807-6459}\inst{9,10}
        \and Fr\'ed\'erick Poidevin\orcidlink{0000-0002-5391-5568}\inst{9,10}
        \and David L\'opez Fern\'andez-Nespral\orcidlink{0000-0002-5402-0002}\inst{9,10}
        \and Alicia L\'opez Oramas\orcidlink{0000-0003-4603-1884}\inst{9,10}
        \and Zexi Niu\orcidlink{0000-0002-3651-0681}\inst{2,1}
        \and Yanan Wang\orcidlink{0000-0003-3207-5237}\inst{2}
        \and Lingzhi Wang\orcidlink{0000-0002-1094-3817}\inst{11,6}
        \and Jennifer Chac\'on\orcidlink{0009-0000-6374-3221}\inst{12}
        \and Jia-Sheng Huang\orcidlink{0000-0001-6511-8745}\inst{6,13}
        \and Ryan Foley\orcidlink{0000-0002-2445-5275}\inst{14}
        \and Kirsty Taggart\orcidlink{0000-0002-5748-4558}\inst{14,15}
        \and Justyn Maund\orcidlink{0000-0003-0733-7215}\inst{16}
        \and Klaas Wiersema\orcidlink{0000-0002-9133-7957}\inst{17}
        \and Samaporn Tinyanont\orcidlink{0000-0002-1481-4676}\inst{18}
        \and Krittapas Chanchaiworawit\orcidlink{0000-0002-9650-4371}\inst{18}
        \and Kanthanakorn Noysena\orcidlink{0000-0001-9109-8311}\inst{18}
        \and Junjie Jin\orcidlink{0000-0002-8402-3722}\inst{2}
        \and Yiming Mao\orcidlink{0000-0003-3184-7733}\inst{2,19}
        \and Beichuan Wang\orcidlink{0009-0001-5324-2631}\inst{1,2}
        \and Yu Zhang\orcidlink{0000-0003-2536-2641}\inst{2}
        \and Min He\orcidlink{0000-0001-6139-7660}\inst{2}
        \and Haiyang Mu\orcidlink{0009-0005-0716-0247}\inst{2}
        \and Ping Chen\orcidlink{0000-0003-0853-6427}\inst{20,21}
        \and Hong Wu\orcidlink{0000-0002-4333-3994}\inst{2,1}
        \and Jifeng Liu\orcidlink{0000-0002-2874-2706}\inst{2,1,3}}

\institute{School of Astronomy and Space Science, University of Chinese Academy of Sciences, Beijing 100049, P.R. China
           \and National Astronomical Observatories, Chinese Academy of Sciences, Beijing 100101, P.R. China
           \and Institute for Frontiers in Astronomy and Astrophysics, Beijing Normal University, Beijing 102206, P.R. China
           \and Instituto de Alta Investigaci\'on, Universidad de Tarapac\'a, Casilla 7D, Arica, 1010069, Chile
           \and Instituto de F\'isica y Astronom\'ia, Universidad de Valpara\'iso, ave. Gran Breta\~na, 1111, Casilla 5030, Valpara\'iso, Chile
           \and Chinese Academy of Sciences South America Center for Astronomy (CASSACA), National Astronomical Observatories, CAS, Beijing 100101, P.R. China
           \and School of Physics and Astronomy, Sun Yat-sen University, Zhuhai 519082, P.R. China
           \and CSST Science Center for the Guangdong-Hong Kong-Macau Greater Bay Area, Sun Yat-sen University, Zhuhai 519082, P.R. China
           \and Instituto de Astrof\'isica de Canarias, V\'ia L\'actea, 38205 La Laguna, Tenerife, Spain
           \and Universidad de La Laguna, Departamento de Astrof\'isica, 38206 La Laguna, Tenerife, Spain
           \and College of Science, Hainan Tropical Ocean University, Sanya 572022, P.R. China
           \and Instituto de Astrof\'isica, Facultad de F\'isica, Pontificia Universidad Cat\'olica de Chile, Campus San Joaqu\'in, Av. Vicu\~na Mackenna 4860, Macul Santiago, Chile, 7820436
           \and Harvard-Smithsonian Center for Astrophysics, 60 Garden Street, Cambridge, MA 02138, USA
           \and Department of Astronomy and Astrophysics, University of California, Santa Cruz, CA 95064, USA
           \and Universities Space Research Association, Huntsville, AL 35805, USA
           \and Department of Physics, Royal Holloway, University of London, Egham TW20 0EX, United Kingdom
           \and Centre for Astrophysics Research, University of Hertfordshire, Hatfield AL10 9AB, UK
           \and National Astronomical Research Institute of Thailand (Public Organization), Chiang Mai, Thailand
           \and University of Chinese Academy of Sciences, 19A Yuquan Rd, Shijingshan District, Beijing 100049, P.R. China
           \and Institute for Advanced Study in Physics, Zhejiang University, Hangzhou 310058, P.R. China
           \and Institute for Astronomy, School of Physics, Zhejiang University, Hangzhou 310058, P.R. China}

\date{Received XXX; accepted XXX}

\abstract
{The light curves of stripped-envelope supernovae (SESNe) are usually attributed to the radioactive decay of $^{56}$Ni. Some SESNe, however, evolve too rapidly to be explained by radioactive heating alone, and other power sources, such as interaction with circumstellar material (CSM) or a central engine, may contribute.}
{We investigate the power sources of SN\,2025mqc, a supernova in the nearby galaxy NGC\,4653 whose light curve declines rapidly after maximum, to test whether CSM interaction can power the light curves of SNe~Ic without narrow emission lines.}
{We present optical photometry and spectroscopy of SN\,2025mqc and compare them with those of other SESNe. We fit its multiband light curves with models powered by $^{56}$Ni decay, magnetar spin-down, and CSM interaction.}
{The light curve of SN\,2025mqc peaks in the brighter part of the luminosity distribution of normal SNe~Ib/Ic and declines much faster than most of these events. We classify it as a Type~Ic SN, as its spectra show no helium features. Both its light curve and its spectra are remarkably similar to those of SNe\,2020oi and 1994I. The CSM+Ni model (with $\sim$0.7\,$M_\odot$ of CSM and $\sim$0.04\,$M_\odot$ of $^{56}$Ni) is strongly preferred over the other two models and reproduces the shape of the light curve. The photometry cannot distinguish a shell-like CSM from a steady wind, and the absence of narrow emission lines suggests that the interaction took place in a compact, optically thick CSM and was hidden beneath the photosphere.}
{SNe\,1994I, 2020oi, and 2025mqc may form a subgroup of rapidly declining SNe~Ic with similar light curves and spectra; in our fits, CSM interaction dominates the peaks of SNe\,2020oi and 2025mqc, whereas SN\,1994I is mainly powered by radioactive decay. Our results show that the light curves of SESNe are not always dominated by radioactive heating, and the inferred dense CSM of SN\,2025mqc points to eruptive mass loss shortly before core collapse.}


\titlerunning{SN\,2025mqc}
\authorrunning{Q. Xi et al.}

\maketitle

\section{Introduction}
\label{sec:intro}

Supernovae (SNe) connect the final stages of stellar evolution to the chemical and dynamical evolution of galaxies. They eject newly synthesized elements and inject energy and momentum into the interstellar medium, contributing to chemical enrichment and stellar feedback \citep{Nomoto2013,KimOstriker2015}. Their light curves and spectra also constrain the progenitors and explosion physics. The traditional spectroscopic classification distinguishes Types~I and II by the absence or presence of conspicuous hydrogen features \citep{Filippenko1997}. This observational division encompasses two principal physical origins: thermonuclear explosions of white dwarfs, associated with SNe~Ia, and the core collapse of massive stars, responsible for most SNe~II, Ib, and Ic \citep{Filippenko1997,Smartt2009}.

SNe~IIb, Ib, and Ic form the class of stripped-envelope supernovae (SESNe), whose progenitors lost most or all of their hydrogen envelopes before core collapse \citep{Smartt2009,Yoon2015}. SNe~IIb retain a thin hydrogen layer and show hydrogen lines only at early times, SNe~Ib show prominent He\,{\sc i} lines but no hydrogen, and SNe~Ic show neither hydrogen nor helium \citep{Filippenko1997,Modjaz2007}. The envelope can be removed by stellar winds or by mass transfer to a binary companion, and the two channels leave progenitors with different masses, compositions, and circumstellar environments \citep{Podsiadlowski1992Binaries,Eldridge2013IbcProgenitors,Yoon2015}.

SESN progenitors range from partially stripped supergiants to exposed helium or carbon--oxygen stars, with binary stripping favored as the main route to hydrogen-envelope loss \citep[e.g.,][]{Eldridge2013IbcProgenitors,Yoon2015,Fang2019Stripping}. Direct imaging has revealed the progenitors or surviving companions of a small number of these SNe \citep[e.g.,][]{Maund2004SN1993J,Cao2013iPTF13bvn,Sun2020SN2006jc,Niu2024SN2017gkk,Niu2025SN2024abfo}, whereas the previously reported Wolf--Rayet progenitor candidate of the Type~Ic SN\,2017ein \citep{VanDyk2018SN2017ein,Kilpatrick2018SN2017ein,Xiang2019SN2017ein} has been excluded by late-time imaging \citep{Zhao2025SN2017ein}. The stars and gas around the explosion sites provide complementary constraints: the stellar populations around SNe~Ic are on average younger than those around SNe~II, IIb, and Ib \citep[e.g.,][]{Kuncarayakti2018ExplosionSites,Sun2023UVEnvironments,Xi2026EnvironmentAge}, while no significant difference in environmental metallicity has been found among the subtypes \citep[e.g.,][]{Galbany2016Metallicities,Pessi2023CCSNEnvironments,Xi2025EnvironmentMetallicity}.

The light curves of SESNe are conventionally attributed to the radioactive decay chain $^{56}$Ni$\rightarrow$$^{56}$Co$\rightarrow$$^{56}$Fe. Energy released by the decay diffuses out of the expanding ejecta and forms the light-curve peak; once the ejecta become transparent, the luminosity follows the $^{56}$Co decay rate, reduced by the escape of $\gamma$-rays \citep{Arnett1982}. Analytic models of this process relate the rise time and peak luminosity to the ejecta mass, kinetic energy, and $^{56}$Ni mass. Applied to SESN samples, they give ejecta masses of a few $M_\odot$ and $^{56}$Ni masses of order $0.1\,M_\odot$ \citep{Prentice2016,Taddia2018}.

Not every SESN fits this picture. The $^{56}$Ni masses inferred from the radioactive tails of SESNe are systematically lower than those derived from their peaks, which points to an additional source of luminosity near maximum light \citep{KhatamiKasen2019,Afsariardchi2021}. Normal SNe~Ib/Ic can also reach peak luminosities above those predicted from the $^{56}$Ni yields of neutrino-driven explosion models \citep{Sollerman2022PeakLuminosities}. Some SESNe also evolve much faster than the bulk of the population, e.g., SNe\,1994I, 2005ek, 2010X, 2020oi, and 2024aecx \citep{Richmond1996SN1994I,Drout2013SN2005ek,Kasliwal2010,Gagliano2022SN2020oi,Xi2026SN2024aecx,Tinyanont2026SN2024aecx}. Their rapid evolution is difficult to explain with standard $^{56}$Ni-powered models, which require very small ejecta masses or little radioactive heating at all \citep{Sauer2006SN1994I,KleiserKasen2014,Rho2021SN2020oi}. SNe~Ibn and Icn, which show relatively narrow emission lines of helium or of carbon and oxygen, reveal that some stripped stars explode inside dense, hydrogen-poor circumstellar material (CSM) lost shortly before core collapse \citep{Hosseinzadeh2017,GalYam2022Icn,Perley2022Icn,Pellegrino2022Icn}.

Several energy sources other than radioactivity can therefore shape SESN light curves. Spin-down of a newly born magnetar can heat the ejecta \citep{KasenBildsten2010}. An energy-budget analysis of SESNe favors additional central-engine activity, with magnetars as one possible power source \citep{Rodriguez2024CentralEngines}. Collisions between the ejecta and CSM convert kinetic energy into radiation \citep{Chatzopoulos2012}, and signs of interaction with hydrogen-poor CSM have been found in several SNe~Ic, including SN\,2020oi \citep{BenAmi2014,Maeda2021SN2020oi,Gagliano2022SN2020oi,Kuncarayakti2022SN2021ocs,Irani2024SN2022oqm}. How much interaction contributes to the light curves of SNe~Ic without narrow lines remains an open question.

Here we present optical photometry and spectroscopy of SN\,2025mqc, a recently discovered Type~Ic SN in the nearby galaxy NGC\,4653. As will be shown in this paper, it exhibits a very rapid decline after maximum followed by a slowly declining late-time tail, an evolution that radioactive decay alone cannot reproduce. It therefore provides a good opportunity to investigate the power sources of rapidly evolving SNe~Ic. Section~\ref{sec:basic} introduces the transient and derives its reddening, and Sect.~\ref{sec:obs} describes the observations. Sections~\ref{sec:lightcurve} and \ref{sec:spectroscopy} present the photometric and spectroscopic evolution. Section~\ref{sec:model} presents the light-curve fits. Section~\ref{sec:interpretation} discusses the CSM and the connection to other rapidly evolving SNe~Ic, and Sect.~\ref{sec:conclusion} summarizes our conclusions.

\section{SN\,2025mqc and Its Host Galaxy}
\label{sec:basic}

\subsection{Discovery, Host Association, and Initial Classification}
\label{sec:discovery}
\label{sec:host}

\begin{figure}[tbp]
 \centering
 \includegraphics[width=\columnwidth]{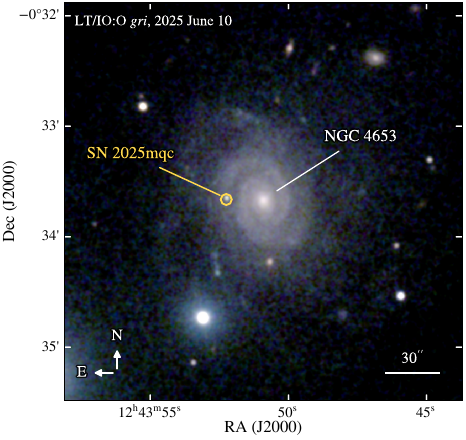}
 \caption{LT/IO:O $gri$ composite of SN\,2025mqc and NGC\,4653, obtained on 2025 June 10. The yellow circle marks the SN position.}
 \label{fig:host_rgb}
\end{figure}

SN\,2025mqc, also known as ATLAS25fue and ZTF25aatdgae, has a redshift of $z=0.0087$. It is located at $\alpha=12^{\rm h}43^{\rm m}52\fs250$ and $\delta=-00\degr33\arcmin39\farcs74$ (J2000), and is projected $\sim20\farcs1$ east and $\sim1\farcs3$ north of the center of NGC\,4653 \citep{ATLASNote2025mqc}. Figure~\ref{fig:host_rgb} shows the SN and its host. NGC\,4653 is a late-type spiral galaxy classified as SAB(rs)cd \citep{deVaucouleurs1991RC3}, with a heliocentric redshift of $z=0.008742$ in the NASA/IPAC Extragalactic Database (NED), consistent with that of the SN. Scaled to our adopted distance (Sect.~\ref{sec:distance}), the z0MGS catalog gives NGC\,4653 a stellar mass of $\log(M_\ast/M_\odot)=10.2\pm0.1$ and a star formation rate of $\approx1.7\,M_\odot\,{\rm yr^{-1}}$, placing it on the local star-forming main sequence \citep{Brinchmann2004,Salim2007,Leroy2019z0MGS}. At this distance, the SN lies $\approx4$\,kpc in projection from the nucleus, or at $\approx0.2$ of the RC3 isophotal radius $R_{25}$. Narrow H$\alpha$ and [N\,{\sc ii}]\,$\lambda6583$ emission from the host is detected at the SN position in our spectra. The Keck~I/LRIS ($t_r=-6.6$\,d) and GTC/OSIRIS+ ($+11.8$\,d) spectra give $\log({\rm [N\,II]\,\lambda6583/H\alpha})=-0.61\pm0.04$, corresponding to a local oxygen abundance of $12+\log({\rm O/H})=8.46\pm0.02$ on the N2 scale of \citet{Marino2013N2}, with a systematic calibration uncertainty of 0.16\,dex.

The Asteroid Terrestrial-impact Last Alert System (ATLAS) reported a discovery epoch of MJD 60826.3 (2025 May 31), with an orange-band magnitude of 18.78\,AB mag \citep{TNSDiscovery2025mqc}. The ATLAS report also noted possible faint precursor activity before this discovery \citep{ATLASNote2025mqc}. Earlier forced photometry contains a marginal cyan-band detection of $c=20.67\pm0.32$\,mag ($3.4\sigma$) at MJD 60820.35, followed 0.56\,d later by an orange-band detection of $o=19.65\pm0.15$\,mag ($7.2\sigma$). We therefore adopt MJD 60820.3 as the first detection, about 6\,d before the reported discovery. Forced photometry on the Zwicky Transient Facility (ZTF; since 2018 March) and ATLAS (since MJD 60812.9) difference images (Sect.~\ref{sec:photometry}) before MJD 60818 shows no detection above $5\sigma$ in single epochs or in bins of up to 30\,d. For $A_r=2.6$\,mag, this excludes precursor emission brighter than $M_r\approx-15.5$\,mag in single ZTF epochs and $-14.5$\,mag in 30-day bins.

A spectrum obtained on June 1 with the Low Resolution Imaging Spectrometer (LRIS) on the Keck~I telescope was reported to the Transient Name Server (TNS) as a Type~Ib classification at $z=0.0087$ \citep{TNSClassification2025mqc,ZTFNote2025mqc}. However, our spectral sequence shows no He\,{\sc i}\,$\lambda\lambda6678,7065$ absorption and supports a Type~Ic classification (Sect.~\ref{sec:synapps}).

Throughout this paper, phases are given in rest-frame days relative to the fitted $r$-band maximum at MJD 60834.0 (see Sect.~\ref{sec:lightcurve}).

\subsection{Distance and Reddening}
\label{sec:distance}
\label{sec:extinction}

We adopt a flow-corrected distance of $D=40.9\pm0.6$\,Mpc and distance modulus $\mu=33.06\pm0.03$\,mag. The distance follows from the NASA/IPAC Extragalactic Database (NED) velocity, $3003\pm29\ {\rm km\,s^{-1}}$, corrected for infall toward Virgo, the Great Attractor, and the Shapley Supercluster \citep{Mould2000}. We use $D=v/H_0$ with $H_0=73.5\pm0.8\ {\rm km\,s^{-1}\,Mpc^{-1}}$ \citep{H0DN2026} and propagate the velocity and $H_0$ uncertainties. This uncertainty does not include peculiar velocities; an uncertainty of 250\,km\,s$^{-1}$ in the corrected velocity would add $\approx0.18$\,mag to $\mu$. The adopted distance agrees with the two Tully--Fisher distances of NGC\,4653 listed in NED, 39.1 and 41.3\,Mpc.

The Keck~I/LRIS spectrum at $t_r=-6.6$\,d shows narrow Na\,{\sc i}\,D absorption at the host redshift, with a combined rest-frame equivalent width of $1.7\pm0.1$\,\AA\ (Fig.~\ref{fig:naid}). The doublet traces absorbing material in the host. Saturation and unresolved velocity structure limit the use of the doublet as a quantitative reddening indicator \citep{Poznanski2012}, so we estimate the color excess by spectral template matching.

We use the spectrum of SN\,2020oi, the closest spectroscopic analogue of SN\,2025mqc (Sect.~\ref{sec:spectral_comparison}), at $t_r=-5.6$\,d, corrected for $E(B-V)=0.133\pm0.030$\,mag \citep{Gagliano2022SN2020oi}, as a template, and fit the total reddening and a gray scaling factor to our spectra at $t_r=-6.9$ and $-6.6$\,d over 4000--7500\,\AA. The two spectra give $E(B-V)=0.99^{+0.07}_{-0.06}$ and $0.91^{+0.05}_{-0.04}$\,mag. We adopt their mean, $E(B-V)=0.95\pm0.10$\,mag, as the total Milky Way plus host-galaxy reddening for the spectral and absolute-magnitude comparisons; its uncertainty includes that of the template reddening and the difference between the two spectra. The Galactic foreground contributes only $E(B-V)_{\rm MW}=0.021$\,mag \citep{Schlafly2011}, so nearly all of the reddening arises in the host. We use the extinction law of \citet[][hereafter CCM89]{Cardelli1989} with $R_V=3.1$, applied at observed wavelengths; our spectra do not constrain $R_V$ independently.

We also estimated the reddening with the CSM+Ni light-curve model, in which the attenuation is a free parameter (Sect.~\ref{sec:model_comparison}). It gives $E(B-V)=0.91^{+0.05}_{-0.07}$\,mag, consistent with the spectroscopic value, although the blackbody spectral energy distribution of the model makes this only a rough check.

\section{Observations and Data Reduction}
\label{sec:obs}

\subsection{Photometry}
\label{sec:photometry}

We obtained follow-up optical imaging with the Liverpool Telescope (LT; \citealt{Steele2001lt}), the Two-meter Twin Telescope (TTT; \citealt{SerraRicart2024ttt}), the Xinglong 60\,cm telescope (XL60; \citealt{Mu2024xl60}), and the Cerro Tololo Inter-American Observatory (CTIO), Sierra Remote Observatories (SRO), and Springbrook Observatory (SBO) nodes of the Thai Robotic Telescope (TRT) Network \citep{Akbar2026trt}. The observations include the LT $griz$, TTT $grizy$, XL60 $BVRI$, TRT-CTO $ugrizRI$, TRT-SRO $BVRI$, and TRT-SBO $VRI$ filters. The light-curve analysis below uses the $g,c,V,o,r,R,i,I,$ and $z$ bands; the $u$, $B$, and $y$ observations are not used because they contain only a few epochs and show few significant detections. We also include forced difference-imaging photometry from ZTF in the $g$ and $r$ bands and from ATLAS in the $c$ and $o$ bands \citep{Masci2019,Tonry2018}.

For TTT, we used the images processed by the automatic TTT pipeline \citep{Alarcon2026GPUPhot}. We processed the follow-up images with \textsc{autophot} \citep{Brennan2022,Brennan2024}, removed the structured host background with \textsc{hotpants} \citep{Becker2015}, and performed point-spread-function photometry on the difference images; measurements with $S/N<3$ are given as $3\sigma$ upper limits. Archival Pan-STARRS1 (PS1; \citealt{Chambers2016}) images were used as the $grizy$ templates, an SDSS image was used as the $u$ template, and TRT-SBO images from 2026 January 22 were used as the $BVRI$ templates. Zero points were tied to PS1 field stars for the Sloan-like bands and to APASS reference photometry for $BV$ \citep{Henden2015}. For the $R$ and $I$ bands, the reference magnitudes were converted from APASS $r$ and $i$ following \citet{Lupton2005} (Appendix~\ref{app:obs}). We retain AB magnitudes for the Sloan-like and ATLAS bands and Vega magnitudes for $BVRI$.

\subsection{Spectroscopy}
\label{sec:specobs}

We obtained nine optical spectra of SN\,2025mqc between 2025 May 31 and July 25, and supplemented them with the publicly available Keck~I/LRIS spectrum obtained on 2025 June 1 (MJD 60827.3; $t_r=-6.6$\,d) and reported to the TNS \citep{TNSClassification2025mqc}, yielding a total of ten spectra spanning $t_r=-7.0$ to $+46.6$\,d (Table~\ref{tab:spec_log}). Our observations include LT/SPRAT, the Gran Telescopio Canarias (GTC)/OSIRIS+, the Xinglong 2.16\,m telescope (XL216)/BFOSC, Shane~3\,m/Kast, the Nordic Optical Telescope (NOT)/ALFOSC, and the Very Large Telescope (VLT)/FORS2.

For Shane~3\,m/Kast \citep{Miller1993Kast}, the slit was placed at the parallactic angle \citep{Filippenko1982}, and the spectrum was reduced with the UCSC Spectral Pipeline \citep{Siebert2019}, including bias and flat-field correction, cosmic-ray rejection, optimal extraction \citep{Horne1986}, wavelength calibration with arc lamps refined with night-sky lines, flux calibration and telluric correction with standard stars, and combination of the blue and red sides. The XL216/BFOSC spectrum was reduced manually with \textsc{iraf}, including bias subtraction, flat-fielding, trace fitting, and extraction. For LT/SPRAT and VLT/FORS2, we used spectra reduced by the respective telescope pipelines. The GTC/OSIRIS+ and NOT/ALFOSC spectra were reduced with \textsc{pypeit} version 1.17.4 \citep{Prochaska2020}.

We correct the spectra for reddening using the CCM89 extinction law with $E(B-V)=0.95$\,mag and $R_V=3.1$ at observed wavelengths, and then transform them to the host rest frame. For display, each spectrum is normalized by the median flux density over 5400--6500\,\AA. Isolated spikes are then replaced by a running median, and the spectrum is smoothed with a Gaussian kernel of 1000--3000\,km\,s$^{-1}$ FWHM, wider for spectra of lower signal-to-noise ratio. The unsmoothed data are shown beneath the smoothed spectra. Table~\ref{tab:spec_log} lists the displayed wavelength ranges.

\section{Light-curve Evolution}
\label{sec:lightcurve}

\subsection{Pre-peak Rise, Post-peak Decline, and Late-time Tail}
\label{sec:lcshape}

\begin{figure*}[!t]
 \centering
 \includegraphics[width=\textwidth]{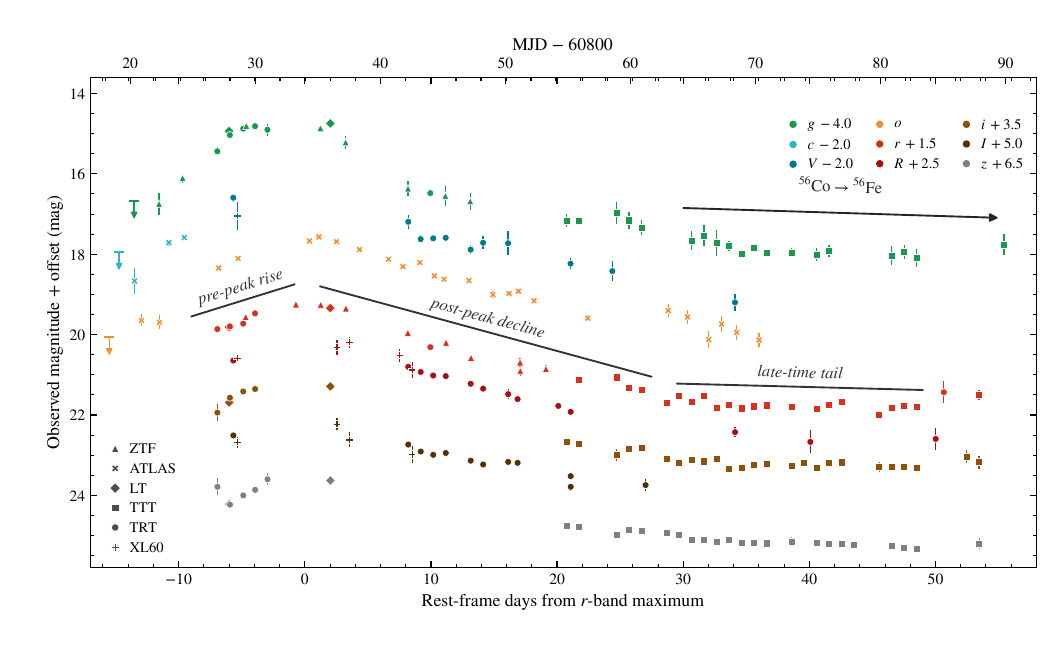}
 \caption{Observed light curves of SN\,2025mqc in $g,c,V,o,r,R,i,I,$ and $z$. Colors identify passbands and symbols identify facilities; the TRT nodes share one symbol. Display offsets are listed in the legend, and magnitude systems are defined in Sect.~\ref{sec:photometry}. Arrows mark pre-discovery upper limits. Black lines sketch the trend of the $r$-band light curve through the three stages described in Sect.~\ref{sec:lcshape}. The lower axis gives rest-frame days from $r$-band maximum at MJD 60834.0, and the upper axis gives MJD$-$60800. The upper-right arrow marks the $^{56}$Co$\rightarrow$$^{56}$Fe reference decline of 0.98\,mag per 100 rest-frame days for complete trapping of the decay energy.}
 \label{fig:lc_no_uUBy}
\end{figure*}

Figure~\ref{fig:lc_no_uUBy} shows the light curves of SN\,2025mqc in all nine optical bands used here. An error-weighted quadratic fit to the $r$-band detections around maximum gives ${\rm MJD}_{r,\max}=60834.0$.

The $r$-band evolution can be divided into the three stages indicated in the figure. During the observed pre-peak rise, the $r$ band brightens by approximately 0.6\,mag in 6\,d, from $r=18.37$ at $t_r=-6.9$\,d to $r=17.75$ at $t_r=-0.7$\,d. The post-peak decline is noticeably rapid. The $r$ band fades by about 1.6\,mag in 20\,d, from $r=17.75$ near maximum to $r=19.35$ at $t_r=+19.1$\,d. The fading begins to slow at around $t_r=+20$\,d. Following the transition over approximately $+20$--$+30$\,d, a late-time tail is established by $+30$--$+35$\,d. The $r$ band then evolves much more slowly, remaining close to 20.3\,mag through about $+50$\,d. LT images at $+230$\,d give $3\sigma$ limits of $g>22.4$, $r>22.3$, $i>22.6$, and $z>21.2$\,mag.

\subsection{Comparison with Other Stripped-envelope Supernovae}
\label{sec:comparison}

\begin{figure*}[!t]
 \centering
 \includegraphics[width=\textwidth]{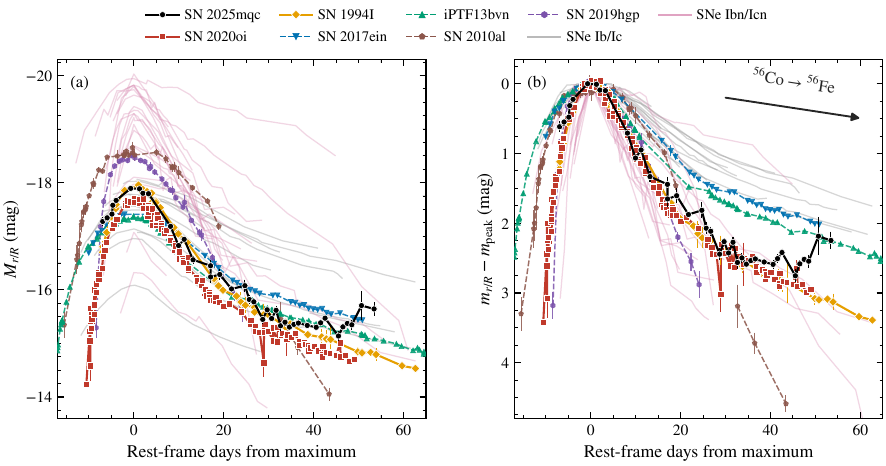}
 \caption{Comparison of (a) absolute $r$/$R$-band light curves and (b) magnitudes relative to each event's peak. SN\,2025mqc, SN\,2020oi, and SN\,1994I (solid lines) are shown together with other named events (dashed lines) and the samples of normal SNe~Ib/Ic (gray) and interacting SNe~Ibn/Icn (pink). Phases are rest-frame days from each event's adopted $r$- or $R$-band maximum. SN\,2025mqc is corrected with $E(B-V)=0.95$\,mag. References are given in Sect.~\ref{sec:comparison}. The upper-right arrow in panel~(b) shows the same $^{56}$Co$\rightarrow$$^{56}$Fe reference slope as in Fig.~\ref{fig:lc_no_uUBy}.}
 \label{fig:ibc_comparison}
\end{figure*}

In Fig.~\ref{fig:ibc_comparison}, we compare SN\,2025mqc with literature samples of normal SNe~Ib/Ic and interacting SNe~Ibn/Icn \citep{Stritzinger2018Photometry,Taddia2018,Holmbo2023,Farias2026Ibn,Ho2023ZTF,Wang2025Ibn,Wang2024Ibn,Perley2022Icn,Pellegrino2022Icn}. We also highlight iPTF13bvn (Ib), SN\,2017ein (Ic), SN\,2010al (Ibn), and SN\,2019hgp (Icn) as representative events of each type \citep{Fremling2016,Xiang2019SN2017ein,Pastorello2015al,GalYam2022Icn}. The rapidly declining Type~Ic SNe\,1994I and 2020oi are included as fast-evolving comparisons \citep{Richmond1996SN1994I,Clocchiatti2008SN1994I,Gagliano2022SN2020oi}.

\begin{figure}[!t]
 \centering
 \includegraphics[width=\columnwidth]{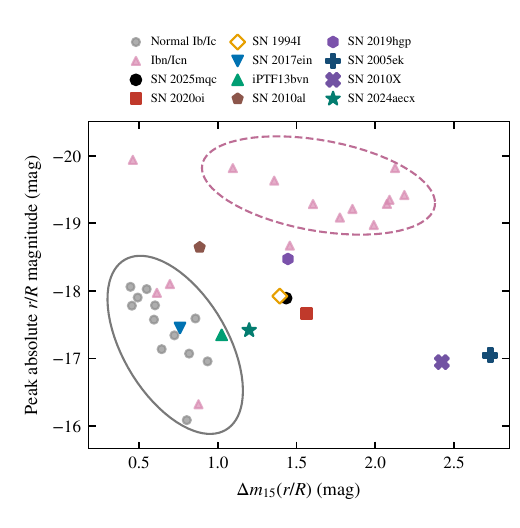}
 \caption{Peak absolute $r/R$ magnitude versus the 15-day rest-frame decline, $\Delta m_{15}=m(t_{\max}+15\,\mathrm{d})-m(t_{\max})$, for SN\,2025mqc and the comparison samples. Colors and symbols follow Fig.~\ref{fig:ibc_comparison}. The fast SNe\,2005ek, 2010X, and 2024aecx (second maximum) are added for comparison. The solid gray and dashed pink ellipses, placed by eye, mark the main concentrations of SNe~Ib/Ic and Ibn/Icn, respectively. The decline is measured by linear interpolation after averaging observations in 0.5-day rest-frame bins, using the adopted peak magnitudes and epochs.}
 \label{fig:lc_evolution}
\end{figure}

Figure~\ref{fig:lc_evolution} shows the peak absolute magnitude, $M_{r/R,{\rm peak}}$, versus the decline in the first 15 rest-frame days after maximum, $\Delta m_{15}(r/R)$, for SN\,2025mqc and the comparison samples. Most normal SNe~Ib/Ic have $\Delta m_{15}\lesssim1$\,mag, while the interacting SNe~Ibn/Icn are generally both more luminous and faster. Interpolation of the $r$-band photometry of SN\,2025mqc gives $\Delta m_{15}(r)\approx1.4$\,mag. It thus declines faster than most normal SNe~Ib/Ic, at a rate that overlaps the early decline rates of SNe~Ibn/Icn, and lies outside the main concentrations of both classes in this diagram.

Under the adopted distances and reddenings, SN\,2025mqc reaches $M_r\approx-17.9$\,mag; the uncertainty of its reddening alone corresponds to $\approx0.27$\,mag. It lies in the brighter part of the normal Ib/Ic distribution and is fainter than most of the interacting Ibn/Icn events in this sample (Fig.~\ref{fig:ibc_comparison}).

SNe\,1994I and 2020oi are the nearest neighbors of SN\,2025mqc in Fig.~\ref{fig:lc_evolution}, and provide the closest matches in peak luminosity and decline timescale. The fast SNe\,2005ek and 2010X are fainter and decline faster ($\Delta m_{15}\approx2.4$--2.7\,mag), and SN\,2024aecx declines more slowly after its second maximum \citep{Drout2013SN2005ek,Kasliwal2010,Xi2026SN2024aecx}. After peak normalization, SN\,2025mqc follows their rapid fading and subsequent change of slope (Fig.~\ref{fig:ibc_comparison}b).

\section{Spectroscopic Evolution and Classification}
\label{sec:spectroscopy}

\subsection{Spectral Evolution}
\label{sec:spec_evolution}
\label{sec:spectral_comparison}
\label{sec:synapps}
\label{sec:postmax_spectra}
\label{sec:late_spectra}

\begin{figure*}[!t]
 \centering
 \includegraphics[width=\textwidth]{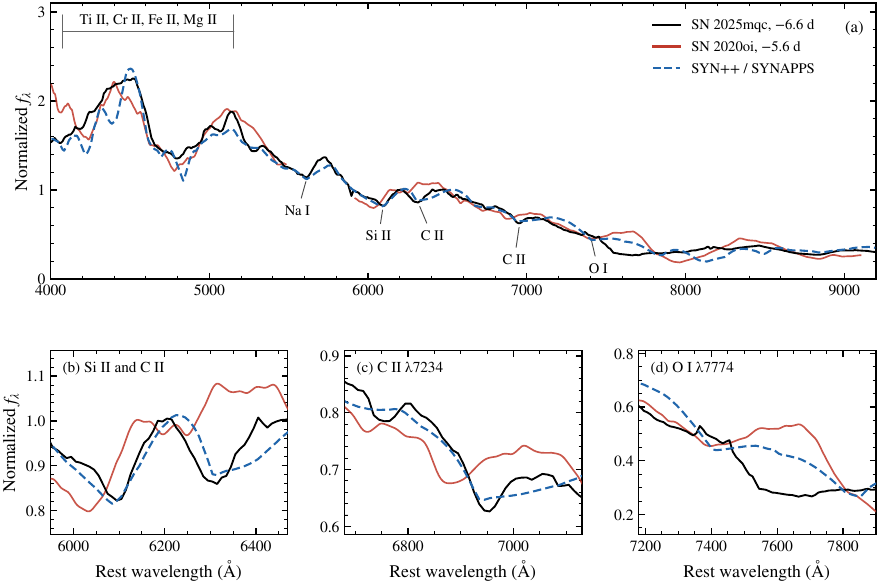}
 \caption{Early spectral comparison and line identification. Black and red solid curves show SN\,2025mqc at $t_r=-6.6$\,d and the SN\,2020oi template at $-5.6$\,d, corrected with $E(B-V)=0.95$ and 0.133\,mag, respectively. The blue dashed curve is the adopted \textsc{syn++}/\textsc{synapps} spectrum. All three are plotted without vertical offsets and normalized over 5400--6500\,\AA. Panel~(a) shows the full model range; panels~(b)--(d) enlarge the Si\,{\sc ii}/C\,{\sc ii}, C\,{\sc ii}\,$\lambda7234$, and O\,{\sc i}\,$\lambda7774$ regions.}
 \label{fig:extinction_template_match}
 \label{fig:synapps}
\end{figure*}

\begin{figure*}[!t]
 \centering
 \includegraphics[width=\textwidth,height=0.76\textheight,keepaspectratio]{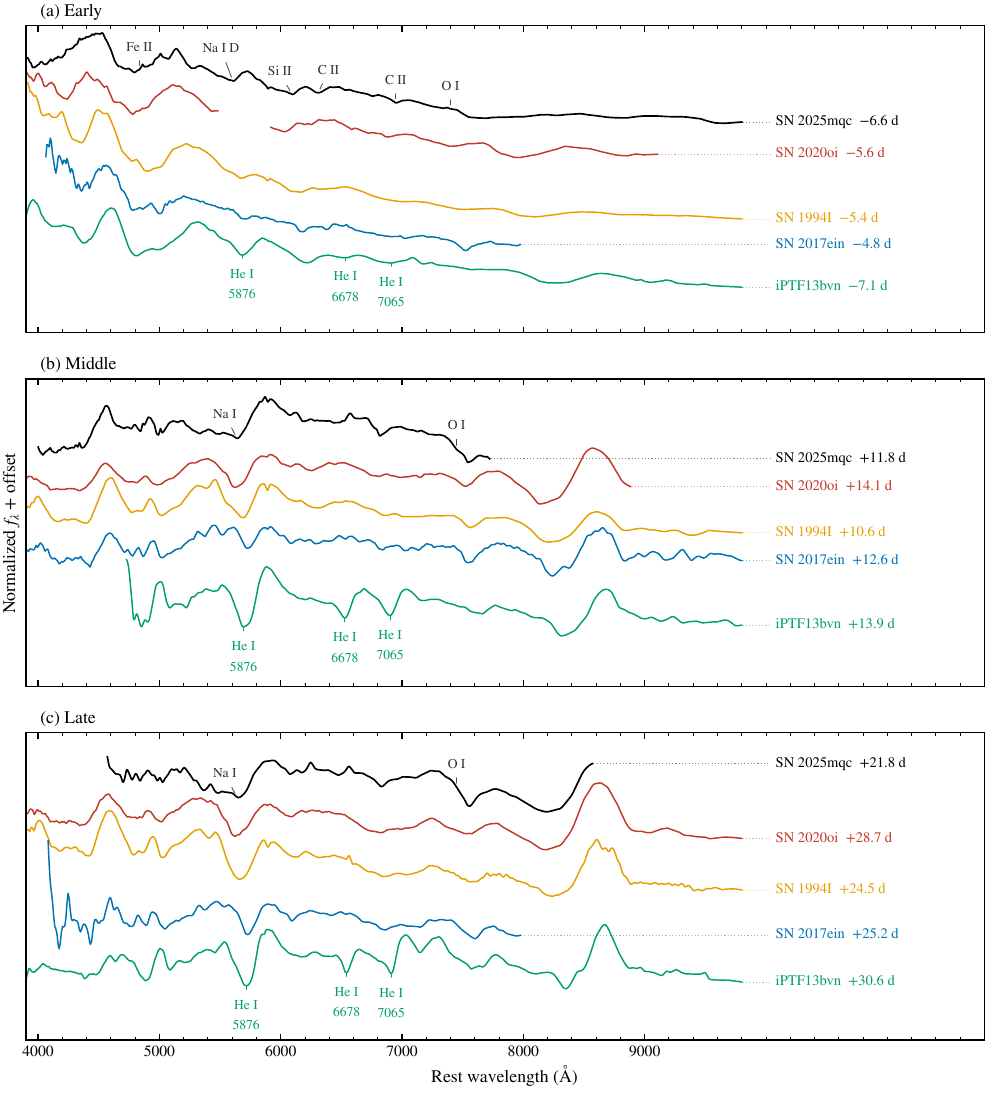}
 \caption{Spectra of SN\,2025mqc, SN\,2020oi, SN\,1994I, SN\,2017ein, and the Type~Ib iPTF13bvn at (a) early, (b) middle, and (c) late phases. Exact rest-frame phases from the adopted $r/R$ maxima are listed beside the spectra. Colors match Fig.~\ref{fig:ibc_comparison}. Each spectrum is dereddened with the value used for the light-curve comparison, shifted to the rest frame, and normalized over 5400--6500\,\AA. Green labels identify the He\,{\sc i} features of iPTF13bvn. Sources are \citet{Fremling2016,Xiang2019SN2017ein,Filippenko1995SN1994I,Gagliano2022SN2020oi}.}
 \label{fig:spectral_types}
\end{figure*}

Figure~\ref{fig:spec_evolution} shows the ten SN\,2025mqc spectra interleaved with the SN\,2020oi sequence by rest-frame phase from $r$-band maximum, and Figs.~\ref{fig:synapps} and \ref{fig:spectral_types} compare them in more detail with SN\,2020oi and other supernovae. Narrow host-galaxy emission and telluric bands are marked separately from the SN features.

Before maximum, at $t_r\approx-7$ to $-6$\,d, the spectra of SN\,2025mqc are remarkably similar to that of SN\,2020oi at $-5.6$\,d (Figs.~\ref{fig:spec_evolution} and \ref{fig:extinction_template_match}). Matching the spectra of the two objects gives the total reddening of $E(B-V)=0.95\pm0.10$\,mag for SN\,2025mqc (Sect.~\ref{sec:extinction}). In both objects, the dereddened flux density peaks around 4400--4500\,\AA, with blended metal absorption across 3600--5200\,\AA\ and troughs near 6100, 6310, and 6950\,\AA. SN\,2025mqc shows two further prominent troughs, near 5600 and 7400\,\AA. The former falls in a gap of the SN\,2020oi spectrum at this phase and the latter is weaker in SN\,2020oi, but both are clearly seen in its subsequent spectra. The two objects also differ in some details. The paired features near 6310 and 6950\,\AA\ are more distinct in SN\,2025mqc than in SN\,2020oi, and the 6100\,\AA\ absorption minimum of SN\,2025mqc lies farther to the red, indicating a lower expansion velocity than in SN\,2020oi at comparable phases.

In Fig.~\ref{fig:spectral_types}, we compare SN\,2025mqc with the Type~Ib iPTF13bvn and the Type~Ic SNe\,2017ein, 1994I, and 2020oi at early, middle, and late phases \citep{Fremling2016,Xiang2019SN2017ein,Filippenko1995SN1994I,Gagliano2022SN2020oi}. At early phases (Fig.~\ref{fig:spectral_types}a), the overall spectral shape of SN\,2025mqc also resembles those of SNe\,1994I and 2017ein, although the individual line depths and absorption positions differ \citep{Sauer2006SN1994I}. In contrast, iPTF13bvn shows the He\,{\sc i}\,$\lambda\lambda5876,6678,7065$ series, and the He\,{\sc i}\,$\lambda6678$ and $\lambda7065$ absorptions are absent from the SN\,2025mqc spectra.

This comparison favors a Type~Ic classification, but the origin of some troughs could still be ambiguous: the one near 5600\,\AA\ could contain He\,{\sc i}\,$\lambda5876$, and the weaker ones between 6100 and 7000\,\AA\ could be produced either by silicon and carbon or by helium. We therefore identify the early features with a \textsc{syn++}/\textsc{synapps} calculation \citep{Thomas2011}, overplotted on the $t_r=-6.6$\,d spectrum of SN\,2025mqc and the SN\,2020oi template in Fig.~\ref{fig:synapps}. The synthetic spectrum covers 4000--9200\,\AA\ and uses a photospheric velocity of $13{,}000\ {\rm km\,s^{-1}}$, a temperature of 13,650\,K, and an exponential optical-depth profile. It associates the 5600\,\AA\ trough with Na\,{\sc i}\,D, the 6100\,\AA\ trough with Si\,{\sc ii}\,$\lambda6355$, and the paired 6310 and 6950\,\AA\ features with C\,{\sc ii}\,$\lambda\lambda6580,7234$. Ti\,{\sc ii}, Cr\,{\sc ii}, Fe\,{\sc ii}, and Mg\,{\sc ii} contribute to the blue blends, and O\,{\sc i}\,$\lambda7774$ contributes near 7400\,\AA. The main features are thus reproduced without any contribution from He\,{\sc i}. With He\,{\sc i} added at the same velocity and temperature, the model predicts He\,{\sc i}\,$\lambda\lambda6678,7065$ absorption that would be clearly detected at the resolution of our spectra, but is not observed. These identifications follow the principal species found in the SN\,2020oi analyses \citep{Gagliano2022SN2020oi,Rho2021SN2020oi}. Based on the spectral comparison and the line identification, we classify SN\,2025mqc as a Type~Ic rather than a Type~Ib SN.

At $t_r=+10.2$ to $+12.8$\,d, the blue continuum of SN\,2025mqc weakens relative to the red, while the Na\,{\sc i}\,D trough deepens and the early Si\,{\sc ii} and C\,{\sc ii} absorptions become less distinct. O\,{\sc i}\,$\lambda7774$ and the Ca\,{\sc ii} near-infrared triplet become prominent. Similarly, SN\,2020oi develops the same main features over $+8.8$ to $+14.1$\,d (Figs.~\ref{fig:spec_evolution} and \ref{fig:spectral_types}). SNe\,1994I and 2017ein also strengthen their metal-line absorption, but show different substructure in the blue blends and different absorption positions. In contrast, iPTF13bvn develops a clear He\,{\sc i} sequence, which is not seen in SN\,2025mqc.

By $t_r=+21.8$\,d, SN\,2025mqc retains the broad Na\,{\sc i}, O\,{\sc i}, and Ca\,{\sc ii} features also seen in SN\,2020oi at $+25.7$ and $+28.7$\,d. The late comparison in Fig.~\ref{fig:spectral_types} shows their common Ic-like morphology alongside SN\,1994I, with differences in the depths and widths of individual features. In the SN\,2025mqc spectrum at $t_r=+46.6$\,d, the broad emission complexes near 6300 and 7300\,\AA\ are consistent with emerging [O\,{\sc i}]\,$\lambda\lambda6300,6364$ and [Ca\,{\sc ii}]\,$\lambda\lambda7291,7324$, and an O\,{\sc i}\,$\lambda7774$ emission component is present. This marks an ongoing transition toward nebular conditions while broad photospheric features still remain.

\subsection{Absorption-line Velocities}
\label{sec:velocities}

In Fig.~\ref{fig:velocity_comparison}, we compare the absorption-minimum velocities of Na\,{\sc i}\,D, Si\,{\sc ii}\,$\lambda6355$, C\,{\sc ii}\,$\lambda6580$, and the Ca\,{\sc ii} near-infrared triplet in SN\,2025mqc and the comparison supernovae. We measure the minima in the locally normalized, smoothed spectra and use the same procedure for the published spectra of SNe\,1994I and 2020oi \citep{Filippenko1995SN1994I,Modjaz2014Spectra,Gagliano2022SN2020oi}. The two early C\,{\sc ii} identifications in SN\,2020oi are tentative.

Before maximum, the Si\,{\sc ii} minima of SN\,2025mqc lie near 6099 and 6093\,\AA, corresponding to $\approx12{,}500\ {\rm km\,s^{-1}}$. This is slightly above SN\,1994I at $-5.4$\,d ($\approx11{,}900\ {\rm km\,s^{-1}}$), below SN\,2020oi at $-5.6$\,d ($\approx15{,}600\ {\rm km\,s^{-1}}$), and above SN\,2017ein at $-4.8$\,d ($\approx8700\ {\rm km\,s^{-1}}$). The faster early Si\,{\sc ii} absorption of SN\,2020oi relative to SN\,1994I is also reported by \citet{Gagliano2022SN2020oi}.

During $+10$ to $+30$\,d, the Ca\,{\sc ii} velocities of SN\,2025mqc and SN\,2020oi remain at roughly $13{,}000$--$15{,}000\ {\rm km\,s^{-1}}$, compared with about $12{,}000$--$13{,}000\ {\rm km\,s^{-1}}$ for SN\,1994I. After about $+20$\,d, the Na\,{\sc i}-dominated troughs of all three objects lie near $12{,}000$--$14{,}000\ {\rm km\,s^{-1}}$.

In summary, SN\,2025mqc occupies the high-velocity side of the normal Ib/Ic distributions in these late Na\,{\sc i} and Ca\,{\sc ii} comparisons and has faster early Si\,{\sc ii} absorption than SN\,2017ein. Its early Si\,{\sc ii} velocity lies between those of SNe\,1994I and 2020oi, and its Ca\,{\sc ii} velocities match those of SN\,2020oi.

\section{Light-curve Modeling}
\label{sec:model}

\subsection{Model Setup}
\label{sec:mosfit}

Several mechanisms have been proposed for rapidly evolving SESN light curves, including short diffusion times, shock heating of nearby material, and additional energy from a central engine \citep{Drout2013SN2005ek,Kleiser2018,Rodriguez2024CentralEngines}. We test these possibilities with the following luminosity models.

We fit three \textsc{mosfit} version 1.2 models \citep{Guillochon2018}: (1) $^{56}$Ni/$^{56}$Co decay alone \citep{Arnett1982}, (2) magnetar spin-down plus $^{56}$Ni decay \citep{KasenBildsten2010}, and (3) CSM interaction plus $^{56}$Ni decay \citep{Chatzopoulos2012}. Each model uses the same set of photometric detections and upper limits, including the two pre-discovery limits, ATLAS $o>20.07$\,mag at MJD 60818.33 and ZTF $g>20.67$\,mag at MJD 60820.32. All fits adopt $D=40.9$\,Mpc, $z=0.0087$, optical opacity $\kappa=0.07\ {\rm cm^2\,g^{-1}}$, and $R_V=3.1$. We sample attenuation through $N_{\rm H}$, using $A_V=N_{\rm H}/(1.8\times10^{21}\ {\rm cm^{-2}})$\,mag \citep{Predehl1995} and the optical extinction law of \citet{ODonnell1994}. With the separate foreground term set to zero, $N_{\rm H}$ parameterizes the total effective attenuation. The CSM model adopts a flat inner ejecta profile ($\delta=0$) and an outer index $n=12$, as expected for convective progenitor envelopes; radiative envelopes give $n\approx10$ \citep{MatznerMcKee1999}, which we test in Appendix~\ref{app:refits}. The circumstellar density follows a power law, $\rho\propto r^{\alpha}$ ($\alpha=-s$ in the notation of \citealt{Chatzopoulos2012}). A steady wind corresponds to $\alpha=-2$, and a constant-density shell, such as might be ejected in a brief eruption, to $\alpha=0$. We leave $\alpha$ free between these two limits, and also repeat the fit with $\alpha$ fixed at $-2$ (wind-like CSM) and at $0$ (shell-like CSM). We sample with \textsc{dynesty} and include an additional photometric-scatter term; we apply no S-corrections, so this term also absorbs residual differences between instruments. All priors are uniform or log-uniform.

\subsection{Comparison of the Luminosity Models}
\label{sec:model_comparison}

\begin{figure*}[!t]
 \centering
 \includegraphics[width=0.88\textwidth]{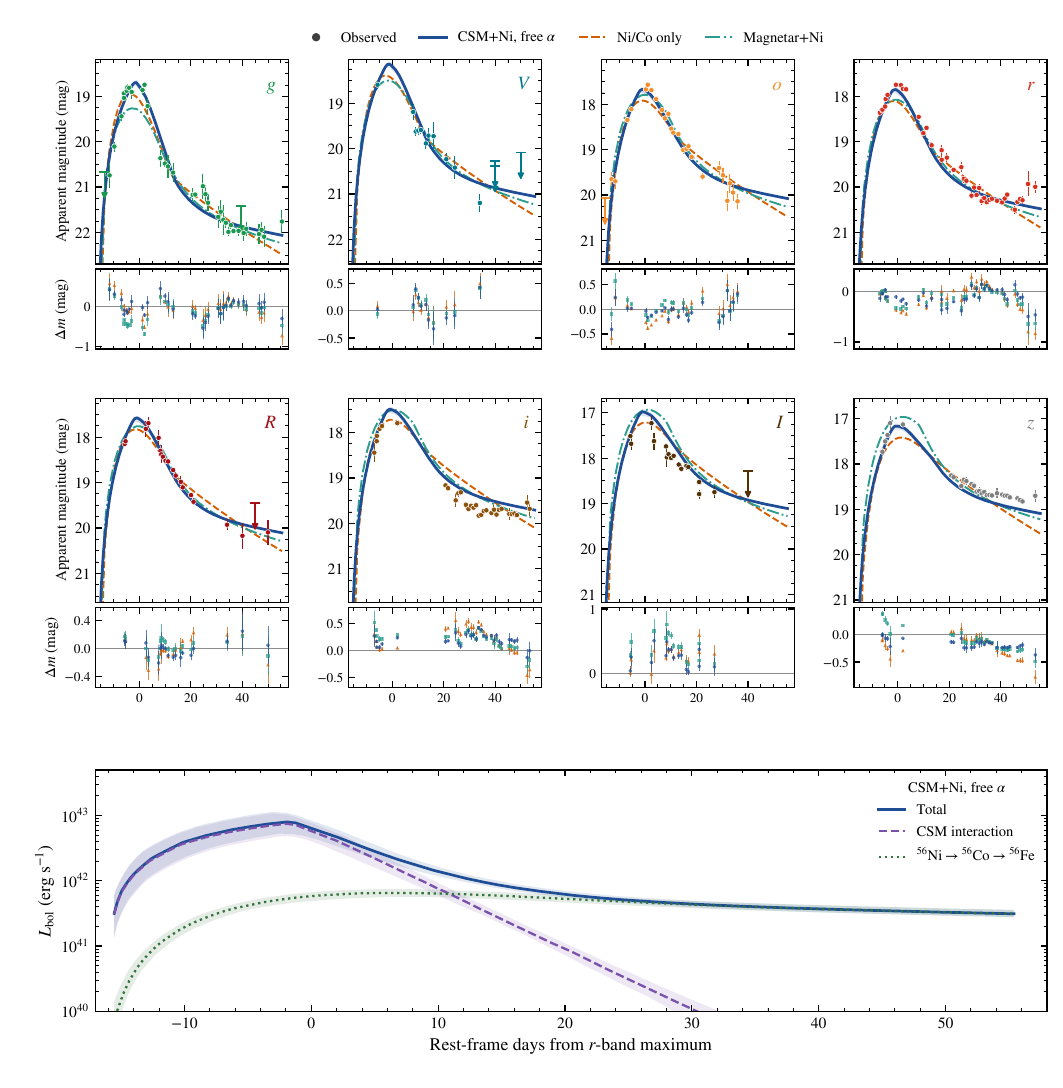}
 \caption{Three luminosity models fitted at $D=40.9$\,Mpc with free attenuation. Upper panels, one per fitted band: observed photometry and the median posterior-predictive light curves of the CSM+Ni (solid; free $\alpha$), Ni/Co-only (dashed), and magnetar+Ni (dash-dotted) models; the band around the CSM+Ni curve encloses the 16th--84th percentiles. Arrows mark upper limits. The small panels below show the residuals (observed minus model) of the three models in the colors of their curves. Lower panel: intrinsic bolometric luminosity of the CSM+Ni model (solid) and its CSM-interaction (dashed) and radioactive (dotted) components, with 16th--84th percentile bands. Phases are rest-frame days from $r$-band maximum. The ATLAS $c$ band, with only three detections before maximum, is not included in the fits.}
 \label{fig:mosfit}
\end{figure*}

In Fig.~\ref{fig:mosfit}, we compare the three models with the data. The Ni/Co-only model approximates the $i/I$ maxima and the initial decline in $V$ and $R$, but underpredicts the peak luminosity in $g$, $o$, $r$, $R$, and $z$. It also fades too rapidly in the late $r$- and $z$-band tail, especially after about $+40$\,d.

The magnetar+Ni model follows much of the initial post-maximum decline, particularly in $V$ and $R$. Its $g$- and $r$-band peaks remain too faint, however, and the late $r$ and $z$ light curves decline more steeply than observed. Adding magnetar spin-down therefore does not resolve the peak-to-tail mismatch within this model setup.

The CSM+Ni model reproduces the rapid rise to maximum, the fast decline immediately after peak, and the slower evolution of the late-time tail, and thus provides the best fit to the multiband light curves. Quantitatively, for the adopted priors, the Bayesian evidence of the CSM+Ni fit with a wind-like CSM ($\ln Z=212.8$) exceeds those of the Ni/Co-only ($153.5$) and magnetar+Ni ($145.4$) fits by 59 and 67, each with an uncertainty of $\approx0.2$, and its rms residual is $0.20$\,mag, compared with $0.27$ and $0.26$\,mag. Because the evidence penalizes additional free parameters, this difference does not simply reflect the larger number of components of the CSM+Ni model. The wind-like and shell-like fits give almost identical light curves: at the epochs of the detections, their predicted magnitudes differ by a median of only 0.02\,mag. Figure~\ref{fig:mosfit} therefore shows only the fit with free $\alpha$. In this fit, the 68\% credible interval of $\alpha$ extends from $-0.90$ to $-0.18$. The Bayesian evidence slightly favors the fixed shell-like over the fixed wind-like profile ($\Delta\ln Z=2.0\pm0.3$). The photometry therefore does not determine the density profile of the CSM.

The fitted attenuation separates the models further. The Ni/Co-only fit favors $E(B-V)\approx0.49$\,mag, about half of the value obtained by spectral matching, and the magnetar+Ni fit either a similar value or, with its magnetic field at the upper bound of the prior, 1.21\,mag (Appendix~\ref{app:refits}). The CSM+Ni model yields $E(B-V)=0.91^{+0.05}_{-0.07}$\,mag, which is consistent with the value of $0.95\pm0.10$\,mag obtained by spectral matching (Sect.~\ref{sec:extinction}). With a common prior of $E(B-V)=0.95\pm0.10$\,mag in all three models, the wind-like CSM+Ni fit still exceeds the Ni/Co-only and magnetar+Ni fits by $\Delta\ln Z=77$ and 96, and adding a prior on the ejecta velocity from the Si\,{\sc ii} absorption ($12{,}500\pm1500$\,km\,s$^{-1}$) does not close this gap (Appendix~\ref{app:refits}).

The luminosity decomposition of the CSM+Ni model (Fig.~\ref{fig:mosfit}, lower panel) shows interaction supplying $\approx91$\% of the luminosity at $r$-band maximum and dominating the emission until $\approx+11$\,d, after which radioactive decay takes over and supplies $86\pm3$\% of the luminosity at $+20$\,d. In this picture, the fast peak is powered by interaction and the late-time tail by $^{56}$Ni.

The bolometric light curve gives a model-independent check (Appendix~\ref{app:pseudobol}): even without ultraviolet flux, its peak of $\approx2.3\times10^{42}$\,erg\,s$^{-1}$ would require $M_{\rm Ni}\approx0.07$--$0.10\,M_\odot$ \citep{Arnett1982,KhatamiKasen2019}, about twice the $0.044\,M_\odot$ that powers its tail.

\subsection{Parameters of the CSM+Ni Model}
\label{sec:mosfit_results}

Table~\ref{tab:csmni_parameters} lists the weighted posterior medians and central 68\% credible intervals (the weighted 16th--84th percentiles) of the CSM+Ni parameters, for the fit with free $\alpha$ and for the wind-like and shell-like fits. With $\alpha$ free, the fit gives $\alpha=-0.49^{+0.31}_{-0.41}$, an ejecta mass $M_{\rm ej}=1.7^{+0.3}_{-0.2}\,M_\odot$, a kinetic energy $E_{\rm K}=0.24^{+0.09}_{-0.05}\times10^{51}$\,erg, and a CSM mass $M_{\rm CSM}=0.7\pm0.1\,M_\odot$, whose inner boundary lies at $R_0=3.2^{+4.8}_{-1.7}$\,au.

We compute $M_{\rm Ni}=f_{\rm Ni}M_{\rm ej}$ within each weighted posterior sample, which preserves the correlation between the ejecta mass and the nickel fraction, and obtain $M_{\rm Ni}=0.040^{+0.005}_{-0.006}\,M_\odot$. The $\gamma$-ray opacity is poorly constrained, and its posterior extends to values far above the effective opacity of $\approx0.03\,{\rm cm^2\,g^{-1}}$ commonly adopted for $^{56}$Co decay. The fit therefore assumes nearly complete $\gamma$-ray trapping over the observed phases; more efficient $\gamma$-ray escape would require a larger $^{56}$Ni mass to power the tail. Fixing $\kappa_\gamma=0.03\,{\rm cm^2\,g^{-1}}$, however, raises $M_{\rm Ni}$ only to $0.043\,M_\odot$, and adopting $n=10$ instead of 12 gives $M_{\rm Ni}=0.035\,M_\odot$ and $M_{\rm CSM}=0.8\,M_\odot$; in both cases, interaction still dominates at maximum (Appendix~\ref{app:refits}).

The shell-like fit gives nearly the same parameters as the fit with free $\alpha$, while the wind-like fit requires a larger ejecta mass ($2.6\,M_\odot$) and a higher interaction efficiency. All three fits agree on a CSM mass of $\approx0.6$--$0.7\,M_\odot$ and a $^{56}$Ni mass of $\approx0.04$--$0.05\,M_\odot$. Since the wind-like and shell-like fits reproduce the light curves equally well (Sect.~\ref{sec:model_comparison}), the photometry alone cannot distinguish between the two density profiles.

\begin{table}
\caption{Posterior parameters of the CSM+Ni model}
\label{tab:csmni_parameters}
\centering
\small
\setlength{\tabcolsep}{3pt}
\begin{tabular}{lccc}
\hline\hline
Parameter & Free $\alpha$ & Wind-like & Shell-like \\
\hline
$\alpha$ & $-0.49^{+0.31}_{-0.41}$ & $-2$ (fixed) & $0$ (fixed) \\
$M_{\rm ej}$ ($M_\odot$) & $1.7^{+0.3}_{-0.2}$ & $2.6^{+0.5}_{-0.8}$ & $1.6^{+0.2}_{-0.1}$ \\
$f_{\rm Ni}$ & $0.024^{+0.005}_{-0.006}$ & $0.019^{+0.008}_{-0.004}$ & $0.024^{+0.004}_{-0.005}$ \\
$M_{\rm Ni}$ ($M_\odot$) & $0.040^{+0.005}_{-0.006}$ & $0.049\pm0.004$ & $0.039\pm0.005$ \\
$E(B-V)$ (mag) & $0.91^{+0.05}_{-0.07}$ & $1.02\pm0.04$ & $0.89\pm0.06$ \\
$t_{\rm exp}$ (MJD) & $60817.3\pm0.5$ & $60818.4\pm0.3$ & $60816.8\pm0.5$ \\
$t_{\rm rise}$ (d) & $16.5\pm0.5$ & $15.4\pm0.3$ & $17.0\pm0.5$ \\
$T_{\rm floor}$ ($10^3$\,K) & $5.4\pm0.3$ & $5.8\pm0.2$ & $5.3\pm0.3$ \\
$\log_{10}\kappa_\gamma$ & $1.2\pm1.7$ & $1.2\pm1.9$ & $1.3^{+1.8}_{-1.9}$ \\
$\sigma$ (mag) & $0.17\pm0.01$ & $0.17\pm0.01$ & $0.17\pm0.01$ \\
$M_{\rm CSM}$ ($M_\odot$) & $0.7\pm0.1$ & $0.61^{+0.10}_{-0.08}$ & $0.7\pm0.1$ \\
$E_{\rm K}$ ($10^{51}$ erg) & $0.24^{+0.09}_{-0.05}$ & $0.29\pm0.08$ & $0.23^{+0.07}_{-0.05}$ \\
$R_0$ (au) & $3.2^{+4.8}_{-1.7}$ & $3.7^{+5.6}_{-2.1}$ & $4.1^{+6.2}_{-2.4}$ \\
$\log_{10}\rho_0$ & $-11.4^{+0.5}_{-0.3}$ & $-10.3\pm0.7$ & $-11.74\pm0.07$ \\
$\epsilon$ & $0.09^{+0.07}_{-0.04}$ & $0.3\pm0.1$ & $0.07^{+0.06}_{-0.03}$ \\
\hline
\end{tabular}
\tablefoot{Weighted posterior medians and central 68\% credible intervals at the adopted distance. The wind-like and shell-like fits fix the CSM density profile at $\rho\propto r^{-2}$ and $\rho\propto r^{0}$, respectively. $E(B-V)$ is the effective total reddening, $t_{\rm exp}$ the explosion epoch, $t_{\rm rise}$ the rest-frame rise time to $r$-band maximum (MJD 60834.0), $T_{\rm floor}$ the photospheric temperature floor, $\kappa_\gamma$ the $\gamma$-ray opacity in ${\rm cm^2\,g^{-1}}$, $\sigma$ the additional photometric scatter, $\rho_0$ the CSM density at $R_0$ in ${\rm g\,cm^{-3}}$, and $\epsilon$ the interaction efficiency. The nickel mass is calculated within each joint sample as $M_{\rm Ni}=f_{\rm Ni}M_{\rm ej}$.}
\end{table}

\section{Discussion}
\label{sec:interpretation}

\subsection{CSM interaction}
\label{sec:hidden}
\label{sec:shock}

In the CSM+Ni interpretation, the collision between the ejecta and the surrounding material supplies the heat for the early peak, and the deposited energy escapes by diffusion as the optically thick shocked shell expands \citep{Kleiser2018}. Although the inner CSM radius $R_0$ and the density at that boundary $\rho_0$ are individually poorly constrained, the CSM mass is well determined (Table~\ref{tab:csmni_parameters}). Together with the fitted density profile, it places the CSM between a few au and $\approx40$\,au ($\approx6\times10^{14}$\,cm). If this material left the star at 100--1000\,km\,s$^{-1}$, as in eruptive mass loss from massive stars \citep{Smith2014}, it was ejected within the final 0.2--2\,yr before core collapse, at an average rate of $\sim0.4$--$4\,M_\odot\,{\rm yr^{-1}}$. Such a rate is orders of magnitude above that of a steady wind and points to an eruptive phase of mass loss shortly before the explosion. Our photometry covers the observing seasons since 2018, including the inferred ejection epoch, but excludes only outbursts brighter than $M_r\approx-15.5$\,mag (Sect.~\ref{sec:discovery}). Material ejected in such an eruption is more naturally described by a shell than by a steady wind, which is why we also considered density profiles shallower than $\rho\propto r^{-2}$ in Sect.~\ref{sec:model}. The slope of $\alpha\approx-0.5$ obtained with $\alpha$ free, and the similar parameters of the shell-like fit, are in line with this picture, although the photometry does not exclude a wind-like profile. The \textit{Swift} X-ray Telescope \citep{Burrows2005XRT} observed SN\,2025mqc four times between $t_r=-6.2$ and $+1.2$\,d (6.2\,ks in total) without a detection. Combining these observations, we obtain a $3\sigma$ upper limit of $1.7\times10^{-3}$\,counts\,s$^{-1}$ in 0.3--10\,keV \citep{Kraft1991,Evans2023LSXPS}, or $L_{\rm X}<2.5\times10^{40}$\,erg\,s$^{-1}$ for 10\,keV bremsstrahlung absorbed by the Galactic \citep{HI4PI2016} and host ($6\times10^{21}$\,cm$^{-2}$, from $A_V\approx2.9$\,mag; \citealt{Guver2009}) columns. The fitted CSM has a column density of $\sim10^{26}$\,cm$^{-2}$ and would absorb X-rays from the shock at these phases, so this limit does not exclude the interaction. We are not aware of radio observations of SN\,2025mqc.

The CSM could be helium-rich, as in SNe~Ibn, or helium-poor (rich in carbon and oxygen), as in SNe~Icn \citep{Dessart2022Ibn,GalYam2022Icn,Perley2022Icn}. However, the light-curve fits alone leave the CSM composition unconstrained. Moreover, our spectra show no clear narrow emission lines or other direct signatures of interaction between the ejecta and the CSM. At $t_r\approx-7$\,d, unresolved He\,{\sc i}, C\,{\sc ii}, and O\,{\sc i} emission lines have rest-frame equivalent widths below 0.25--1.6\,\AA\ ($3\sigma$). Narrow-line strengths depend on excitation and radiative transfer, and can be weak or concealed when the interaction region lies below an optically thick photosphere \citep{Dessart2022Ibn,AndrewsSmith2018}. An asymmetric CSM provides another way to retain ordinary Ic photospheric spectra during interaction. For example, an equatorial ring or torus can concentrate the collision into a small fraction of the ejecta while its radiation is reprocessed beneath the expanding photosphere \citep{AndrewsSmith2018}. Such a geometry is also suggested by the optical depth: for $\kappa=0.07\,{\rm cm^2\,g^{-1}}$, $\approx0.7\,M_\odot$ of CSM within $\approx40$\,au has $\tau\gtrsim20$, so a spherical CSM of this mass would initially hide the ejecta, whereas we observe normal Type~Ic photospheric spectra at $t_r\approx-7$\,d. The CSM parameters from our spherical model should therefore be regarded as indicative.

Mass loss through the outer Lagrange points of a binary can form equatorial outflows \citep{Pejcha2016Equatorial}, and late mass transfer from a stripped star can produce dense hydrogen-poor CSM close to the progenitor \citep{WuFuller2022MassLoss,Ercolino2025Interacting,Warwick2026BinaryCSM}. A compact companion is a plausible participant. In the solar-metallicity population models of \citet{Souropanis2026Binaries}, the dominant Type~Ic channel starts from a binary in which the initially more massive star evolves first and collapses to a black hole; the initially less massive secondary is subsequently stripped in the resulting black-hole binary and explodes as an SN~Ic. These channels offer a physical route to the concentrated, asymmetric CSM suggested for SN\,2025mqc.

The fitted ejecta mass and kinetic energy correspond to a characteristic velocity $(10E_{\rm K}/3M_{\rm ej})^{1/2}\approx4900$\,km\,s$^{-1}$, well below the $\approx12{,}500$\,km\,s$^{-1}$ of the early Si\,{\sc ii} absorption. Absorption-line velocities trace the line-forming layers, while light-curve velocities describe a bulk or effective expansion scale. Their relation depends on the structure of the ejecta and heated outer material. Radioactive light-curve models of SESNe usually adopt a line velocity measured near maximum as the characteristic ejecta velocity, which breaks the degeneracy between $M_{\rm ej}$ and $E_{\rm K}$ and makes the two velocities agree by construction \citep[e.g.,][]{Prentice2016,Taddia2018}. In our fits $E_{\rm K}$ is instead a free parameter constrained by the photometry alone, whereas the pre-maximum Si\,{\sc ii} minimum samples the faster outer ejecta. The difference may also indicate that the one-zone model underestimates the kinetic energy, so the fitted $E_{\rm K}$ and $M_{\rm ej}$ should be treated with caution.

\subsection{A Subgroup of Rapidly Evolving SNe~Ic}
\label{sec:2020oi}
\label{sec:analogue_models}

SNe\,1994I, 2020oi, and 2025mqc share several observed properties. All three show the photospheric spectra of Type~Ic SNe, and the combined spectral sequence of SN\,2025mqc and SN\,2020oi shows that the resemblance persists through multiple phases (Figs.~\ref{fig:spectral_comparison_2020oi} and \ref{fig:spectral_types}). They reach similar peak magnitudes of $M_{r/R}\approx-17.7$ to $-17.9$\,mag, decline by $\Delta m_{15}\approx1.4$--$1.6$\,mag, and then change to slower fading (Figs.~\ref{fig:ibc_comparison} and \ref{fig:lc_evolution}). We therefore suggest that they form a subgroup of rapidly evolving SNe~Ic. With only three members, we cannot yet tell whether this subgroup is distinct or the fast end of a continuous distribution.

Previous studies of SNe\,1994I and 2020oi mainly modeled their light curves with radioactive decay alone, which requires low ejecta masses of $0.7$--$1.2\,M_\odot$ \citep{Richmond1996SN1994I,Sauer2006SN1994I,Rho2021SN2020oi,Gagliano2022SN2020oi}. However, as \citet{Gagliano2022SN2020oi} found for SN\,2020oi, a purely radioactive model cannot fit the bright peak and the late-time tail at the same time: their fit was restricted to the first 30\,d after explosion, because including later photometry produced a model that underpredicted the bolometric luminosity. This is the same mismatch that we find for SN\,2025mqc (Sect.~\ref{sec:model_comparison}). SN\,2020oi also has independent evidence for CSM from its early optical/ultraviolet excess and structured radio-emitting environment \citep{Gagliano2022SN2020oi,Maeda2021SN2020oi}.

We therefore apply the CSM+Ni model, with free $\alpha$ and attenuation, to SNe\,1994I and 2020oi. The distances are fixed at 8.32 and 17.1\,Mpc, respectively, and we fit the observed, not dereddened, detections earlier than 50 rest-frame days after each object's $R$- or $r$-band maximum. Figure~\ref{fig:analogue_models} shows the fits and Table~\ref{tab:analogue_csmni} gives the inferred parameters. The models reproduce the rise to optical maximum, the rapid post-peak decline, and the subsequent slower fading of both supernovae. Their fitted attenuations are, however, consistent with zero, below the reddening adopted in the literature (e.g., $E(B-V)=0.133$\,mag for SN\,2020oi; \citealt{Gagliano2022SN2020oi}), and their ejecta masses and kinetic energies differ from previous estimates, so these parameters should be regarded as indicative. For SN\,2020oi, the fitted CSM lies within $\approx66$\,au ($\approx1\times10^{15}$\,cm), largely inside the radii probed by its radio emission \citep{Maeda2021SN2020oi}; a joint model of the optical and radio data would test whether the two constraints are consistent. The multiband light curves of all three objects are thus reproduced by the same model, although the relative importance of interaction differs strongly among them (see below). The subgroup is therefore defined by shared observed properties rather than by a demonstrated common power source.

The CSM properties and the relative contributions of the two power sources nevertheless differ among the three events (Tables~\ref{tab:csmni_parameters} and \ref{tab:analogue_csmni}). The $\approx0.7\,M_\odot$ of CSM inferred for SN\,2025mqc lies between the $\approx1.6\,M_\odot$ inferred for SN\,2020oi and the much smaller, poorly constrained mass of $\sim10^{-2}\,M_\odot$ preferred by our SN\,1994I fit. The inner CSM radii are a few au in all three fits, although they are individually poorly constrained. SNe\,2025mqc and 2020oi also share shallow modeled density profiles ($\alpha\approx-0.5$ and $-0.4$), whereas SN\,1994I prefers a nearly wind-like one ($\alpha\approx-1.8$). In SN\,2020oi, as in SN\,2025mqc, interaction supplies more than 90\% of the luminosity at maximum and radioactive decay powers the tail. In SN\,1994I, with its much less massive CSM, radioactive decay already dominates at maximum, where interaction supplies only $\approx6$\% of the luminosity, and the two sources become comparable only at late times ($\approx55$\% from interaction at $+45$\,d). The mass and radial scale of the CSM of SN\,2025mqc fall within the ranges of $\sim10^{-2}$--$1\,M_\odot$ and $10^{13}$--$10^{16}$\,cm inferred for several interacting, hydrogen-poor SNe \citep{WuFuller2022MassLoss}. Dense material of this kind connects SN\,2025mqc to the circumstellar environments of SNe~Ibn/Icn \citep{Hosseinzadeh2017,Perley2022Icn,Pellegrino2022Icn}.

Further members observed from the rise into the nebular phase, together with radio constraints on their environments, will establish the range of physical conditions within this subgroup.

\subsection{Diversity of Power Sources in Stripped-envelope Supernovae}

Radioactive decay is the basic luminosity source of ordinary SNe~Ib/Ic: the $^{56}$Ni--$^{56}$Co decay chain shapes their peaks and sustains their tails, and variations in ejecta mass, expansion, and nickel yield account for much of the observed diversity \citep{Arnett1982,Prentice2016,Taddia2018}. Other energy sources can modify this radioactive foundation at different phases.

CSM interaction converts ejecta kinetic energy into radiation and can dominate the early luminosity, as we propose for SNe\,2025mqc and 2020oi, whereas it plays a smaller role in the related SN\,1994I (Sect.~\ref{sec:2020oi}). In other SNe~Ic, interaction revealed itself differently: in SN\,2021ocs through a nebular spectrum at about 150\,d dominated by oxygen and magnesium emission lines \citep{Kuncarayakti2022SN2021ocs}, and in SN\,2022oqm through a short-lived blue initial peak and highly ionized carbon and oxygen features produced by a small mass of carbon- and oxygen-rich CSM \citep{Irani2024SN2022oqm}.

Further sources include central engines, surviving companions, and shock-heated material. Magnetar spin-down can heat the ejecta \citep{KasenBildsten2010}, as favored for SN\,2011kl, associated with the ultra-long GRB\,111209A \citep{Greiner2015SN2011kl}, but our fits disfavor it for SN\,2025mqc (Sect.~\ref{sec:model_comparison}). Fallback accretion onto the newly formed neutron star or black hole can supply additional power \citep{DexterKasen2013Fallback}, and a relativistic or choked jet deposits energy in the ejecta and an expanding cocoon \citep{NakarPiran2017Cocoons}, as in the broad-lined Type~Ic SN\,2009bb \citep{Soderberg2010SN2009bb,Pignata2011SN2009bb}. A surviving companion can feed the compact remnant after the explosion, as proposed for the approximately 12.4-day modulations of SN\,2022jli \citep{Moore2023SN2022jli,Chen2024SN2022jli}, and repeated passages of a neutron star through a companion envelope can produce additional heating or light-curve bumps \citep{HiraiPodsiadlowski2022}. Finally, cooling of shock-heated extended material can dominate an early, rapidly fading peak before the radioactive maximum, as in the low-mass SNe\,2019dge and 2023zaw and the ultra-stripped candidate iPTF14gqr \citep{Yao2020SN2019dge,Das2024SN2023zaw,Moore2025SN2023zaw,De2018iPTF14gqr}, and cooling and oxygen recombination in ejecta with very little nickel have been proposed for the rapid decline and weak tail of SN\,2010X \citep{Kasliwal2010,KleiserKasen2014}.

\section{Conclusions}
\label{sec:conclusion}

We have presented optical photometry and spectroscopy of SN\,2025mqc in NGC\,4653. Its spectra show Na\,{\sc i}, Si\,{\sc ii}, C\,{\sc ii}, O\,{\sc i}, and Ca\,{\sc ii} lines without broad He\,{\sc i}, which identifies it as a Type~Ic SN, and develop [O\,{\sc i}] and [Ca\,{\sc ii}] emission by $+47$\,d. Its light curve is unusual in two respects. The peak, at $M_r\approx-17.9$\,mag, lies in the brighter part of the luminosity distribution of normal SNe~Ib/Ic. The post-peak decline is very rapid: SN\,2025mqc fades by 1.6\,mag in $r$ within 20\,d ($\Delta m_{15}(r)\approx1.4$\,mag), much faster than most normal SNe~Ib/Ic and comparable to the early decline of the interacting SNe~Ibn/Icn, before flattening into a slow tail after $\approx+30$\,d. Both the light curve and the spectral sequence closely match those of SN\,2020oi, and matching the earliest spectra to an SN\,2020oi template gives $E(B-V)=0.95\pm0.10$\,mag.

Among radioactive, magnetar, and CSM-interaction models, CSM+Ni reproduces the fast peak and the late-time tail best, with a much higher Bayesian evidence ($\Delta\ln Z\geq59$) and at an attenuation consistent with spectral matching, although it does not fit all bands equally well. This preference persists when all three models share a prior on the reddening, and even without ultraviolet flux, the bolometric peak would require about twice as much $^{56}$Ni as the tail. In the fit with a free CSM density slope, interaction with $\approx0.7\,M_\odot$ of CSM powers the peak, and the decay of $\approx0.04\,M_\odot$ of $^{56}$Ni powers the tail; the inferred ejecta mass is $\approx1.7\,M_\odot$. The rapid post-peak decline thus marks the end of the interaction-powered emission, after which the fainter radioactive heating dominates (from $\approx+11$\,d). With the CSM density slope left free, the fit gives $\rho\propto r^{-0.5}$, but a wind-like CSM ($\rho\propto r^{-2}$) reproduces the light curves equally well and gives similar CSM and $^{56}$Ni masses, so the photometry does not determine the density profile. The same model also reproduces the light curves of SNe\,1994I and 2020oi, although interaction contributes little to the peak of SN\,1994I. SNe\,1994I, 2020oi, and 2025mqc may represent a subgroup of rapidly evolving SNe~Ic, and the hidden interaction in SN\,2025mqc adds to the diversity of power sources among stripped-envelope supernovae.

\begin{acknowledgements}

We thank Yinan Zhu and all the other observers for their help with the observations.

This work is funded by the Strategic Priority Research Program of the Chinese Academy of Sciences grants No. XDB0550102 (part of No. XDB0550100) and No. XDB0550303 (part of No. XDB0550300), the National Natural Science Foundation of China grant No. 12303051, and the China Manned Space Program No. CMS-CSST-2025-A14. ET and FEB gratefully acknowledge funding from ANID CATA-BASAL FB210003 and FONDECYT Regular 1241005; ET also acknowledges FONDECYT Regular 1250821, and FEB acknowledges ECOS-ANID ECOS240037. This project has received funding from the European Research Council (ERC) under the European Union’s Horizon Europe research and innovation programme (grant agreement No. 101221278, project OUTLIERS). D.A. also acknowledges financial support from the Spanish Ministry of Science and Innovation (MICINN) under the 2021 Ramón y Cajal program MICINN RYC2021-032609. This work is part of grant CEX2025-001609-S, awarded to the Instituto de Astrofísica de Canarias under the Severo Ochoa Centre of Excellence program and funded by MICIU/AEI/10.13039/501100011033. FP acknowledges support from the MICINN under grant numbers PID2022-141915NB-C21 and PID2022-137779OB-C44. WXL is supported by the NSFC (Grant Nos. 12120101003 and 12373010), the National Key R\&D Program of China (Grant Nos. 2022YFA1602902 and 2023YFA1607804), the Strategic Priority Research Program of the Chinese Academy of Sciences (Grant Nos. XDB0550100 and XDB0550000), and the NAOC Programs (Grant Nos. E5ZB7801). This work is supported by the China-Chile Joint Research Fund (CCJRF No.2301) and the Chinese Academy of Sciences South America Center for Astronomy (CASSACA) Key Research Project E52H540301. ZG is supported by FONDECYT Iniciación project 11260176.

This article includes observations made in the Two-meter Twin Telescope (TTT) that Light Bridges operates at the Teide Observatory (Instituto de Astrofísica de Canarias - IAC) in Tenerife, Canary Islands (Spain). The Observing Time Rights (DTO) supporting this research were provided by RICTEL TTT, S.A.

Based on observations made with the Thai Robotic Telescopes under programID TRTC12B\_003, operated by the National Astronomical Research Institute of Thailand (Public Organization). Generative large language models were used under the authors' supervision for coding, plotting, and language editing; the authors take full responsibility for the content.

\end{acknowledgements}

\textit{Data availability.} The photometry of SN\,2025mqc is available at the CDS via anonymous ftp to \url{cdsarc.cds.unistra.fr} (130.79.128.5) or via \url{https://cdsarc.cds.unistra.fr/viz-bin/cat/J/A+A/}.

\bibliographystyle{aa}
\bibliography{2025mqc}

\begin{appendix}
\section{Additional observational data}
\label{app:obs}

The $R$- and $I$-band reference magnitudes (Sect.~\ref{sec:photometry}) were converted from APASS $r$ and $i$ with the transformations of \citet{Lupton2005},
\[
R = r - 0.2936(r-i) - 0.1439,
\]
and
\[
I = i - 0.2444(r-i) - 0.3820.
\]

\begin{figure}[tbp]
 \centering
 \includegraphics[width=\columnwidth]{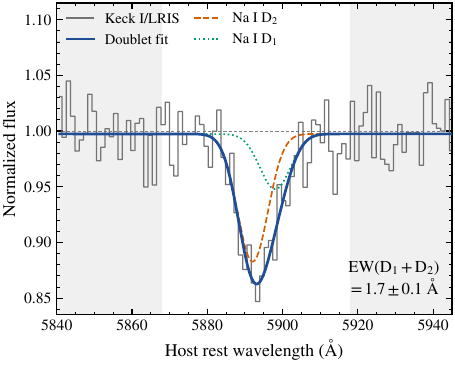}
 \caption{Narrow Na\,{\sc i}\,D absorption at the host redshift in the Keck~I/LRIS spectrum at $t_r=-6.6$\,d, with the fitted doublet and its two components. Shaded regions mark the continuum windows. The combined rest-frame equivalent width is $1.7\pm0.1$\,\AA.}
 \label{fig:naid}
\end{figure}

Figure~\ref{fig:naid} shows the narrow Na\,{\sc i}\,D absorption used in Sect.~\ref{sec:extinction}, and Table~\ref{tab:spec_log} lists the spectroscopic observations.

\begin{table}
\caption{Spectroscopic observations of SN\,2025mqc}
\label{tab:spec_log}
\centering
\small
\setlength{\tabcolsep}{4pt}
\begin{tabular}{llrrr}
\hline\hline
UT date & Telescope/ & MJD & Phase & Wavelength \\
 & instrument & & (d) & range ($\mathrm{\mathring{A}}$) \\
\hline
2025-05-31 & LT/SPRAT & 60826.9 & $-7.0$ & 4910--8010 \\
2025-05-31 & GTC/OSIRIS+ & 60827.0 & $-6.9$ & 3630--7720 \\
2025-06-01 & Keck~I/LRIS & 60827.3 & $-6.6$ & 3210--10180 \\
2025-06-01 & LT/SPRAT & 60827.9 & $-6.0$ & 4910--8010 \\
2025-06-07 & XL216/BFOSC & 60833.6 & $-0.4$ & 5410--8850 \\
2025-06-18 & Shane~3\,m/Kast & 60844.3 & $+10.2$ & 4510--10200 \\
2025-06-19 & GTC/OSIRIS+ & 60845.9 & $+11.8$ & 4010--7720 \\
2025-06-20 & NOT/ALFOSC & 60846.9 & $+12.8$ & 4510--9590 \\
2025-06-29 & VLT/FORS2 & 60856.0 & $+21.8$ & 4580--8560 \\
2025-07-25 & VLT/FORS2 & 60881.0 & $+46.6$ & 4580--8560 \\
\hline
\end{tabular}
\tablefoot{Phases are rest-frame days from $r$-band maximum (MJD 60834.0).}
\end{table}

\section{Spectral sequence}
\label{app:sequence}

\begin{figure*}[!t]
 \centering
 \includegraphics[width=\textwidth,height=0.84\textheight,keepaspectratio]{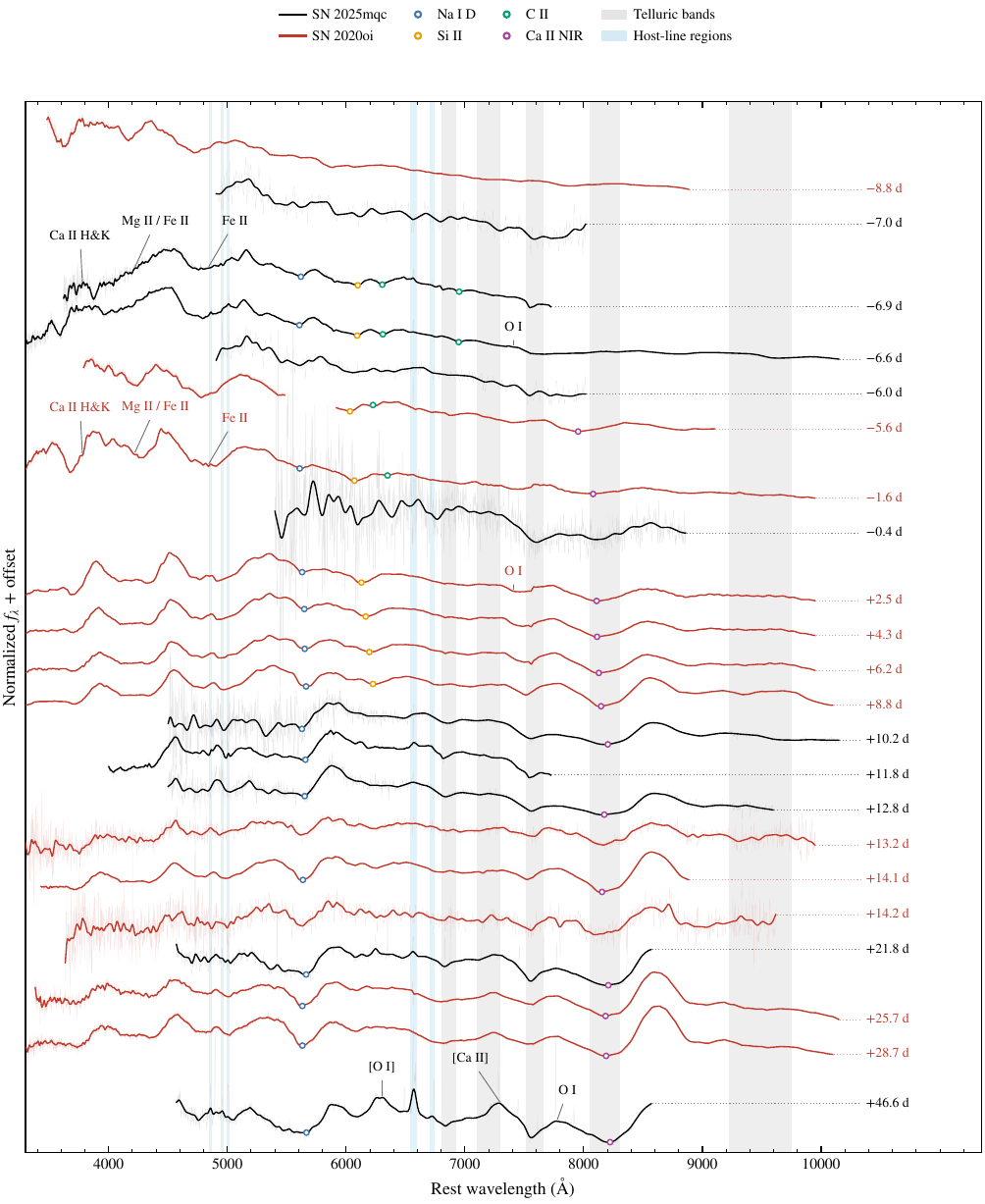}
 \caption{Spectral evolution of SN\,2025mqc (black) and SN\,2020oi (red) in one coordinate system, ordered by phase from each object's $r$-band maximum. All ten SN\,2025mqc and twelve SN\,2020oi spectra are shown. Spectra are corrected with $E(B-V)=0.95$ and 0.133\,mag, respectively, shifted to the rest frame, normalized over 5400--6500\,\AA, and smoothed as in Sect.~\ref{sec:specobs}. A common flux multiplier and individual vertical offsets improve visibility; faint traces show the unsmoothed spectra. Colored circles mark absorption minima of both objects, and labels identify additional metal, oxygen, and emerging nebular features. Gray and light-blue regions indicate telluric bands and narrow host lines. The SN\,2020oi spectra are from \citet{Gagliano2022SN2020oi}.}
 \label{fig:spec_evolution}
 \label{fig:spectral_comparison_2020oi}
\end{figure*}

Figure~\ref{fig:spec_evolution} shows the full spectral sequences of SNe\,2025mqc and 2020oi discussed in Sect.~\ref{sec:spec_evolution}.

\section{Absorption-line velocities}
\label{app:velocities}

\begin{figure*}[!t]
 \centering
 \includegraphics[width=\textwidth]{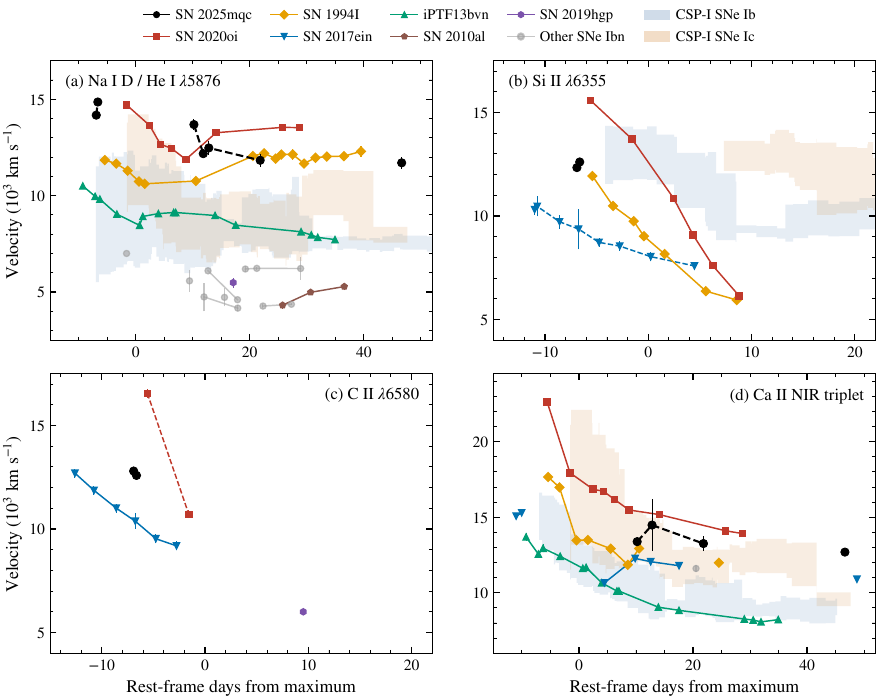}
 \caption{Absorption-minimum velocities of (a) Na\,{\sc i}\,D / He\,{\sc i}\,$\lambda5876$, (b) Si\,{\sc ii}\,$\lambda6355$, (c) C\,{\sc ii}\,$\lambda6580$, and (d) the Ca\,{\sc ii} near-infrared triplet. Colors match Fig.~\ref{fig:ibc_comparison}. Shaded regions are the CSP-I rolling means and $1\sigma$ dispersions for SNe~Ib and Ic \citep{Holmbo2023}; gray points are additional SNe~Ibn \citep{Pastorello2015ed,Shivvers2017Ibn,Gangopadhyay2022Ibn,Dong2024Ibn,Gangopadhyay2026Ibn}. Panel~(a) traces Na\,{\sc i} for the Ic objects and He\,{\sc i} or its blend with Na\,{\sc i} for the helium-rich objects. We use the relativistic Doppler convention, with reference wavelengths of 5892.0, 5875.62, and 8579.1\,\AA\ for Na\,{\sc i}, He\,{\sc i}, and the Ca\,{\sc ii} blend. CSP-I and SN\,2019wep phases use $B$- and $V$-band maximum, respectively; the others use the adopted $r/R$ maxima. Error bars give the uncertainty in the position of each minimum. The broad C\,{\sc ii} velocity of SN\,2019hgp is from \citet{GalYam2022Icn}.}
 \label{fig:velocity_comparison}
\end{figure*}

Figure~\ref{fig:velocity_comparison} shows the absorption-minimum velocities discussed in Sect.~\ref{sec:velocities}.

\section{CSM+Ni fits to SNe\,1994I and 2020oi}
\label{app:analogues}

\begin{figure}[!htb]
 \centering
 \includegraphics[width=0.9\columnwidth]{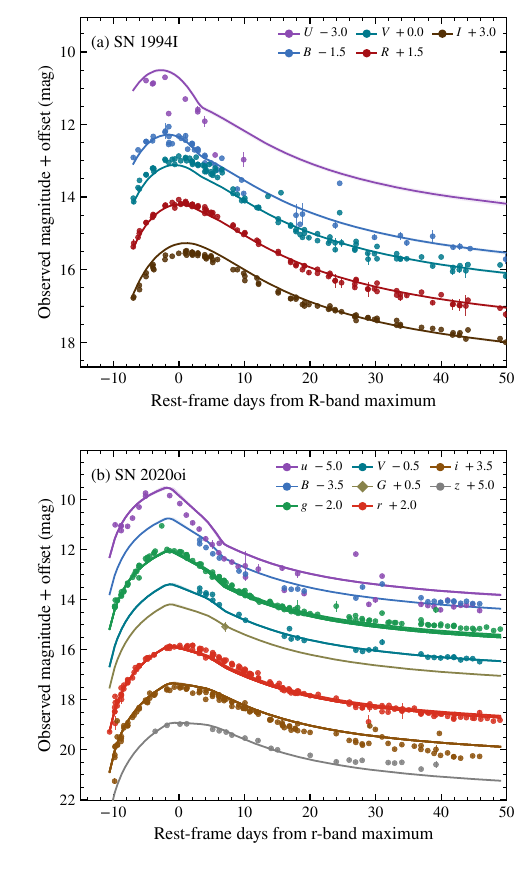}
 \caption{Multiband CSM+Ni fits, with free $\alpha$, to (a) SN\,1994I and (b) SN\,2020oi. Magnitudes are plotted in their native systems with the offsets given in the legends. Curves show the posterior median and shading encloses the 16th--84th percentiles. Phases are rest-frame days from the adopted $R$-band maximum of SN\,1994I (MJD 49451.42) and $r$-band maximum of SN\,2020oi (MJD 58866.16). The fits use the detections before $+50$\,d.}
 \label{fig:analogue_models}
\end{figure}

Figure~\ref{fig:analogue_models} and Table~\ref{tab:analogue_csmni} show the CSM+Ni fits to SNe\,1994I and 2020oi discussed in Sect.~\ref{sec:2020oi}.

\begin{table}
\caption{Posterior parameters of the comparison-object CSM+Ni fits}
\label{tab:analogue_csmni}
\centering
\small
\begin{tabular}{lcc}
\hline\hline
Quantity & SN\,1994I & SN\,2020oi \\
\hline
Density exponent $\alpha$ & $-1.83^{+0.20}_{-0.12}$ & $-0.36\pm0.20$ \\
$M_{\rm ej}$ ($M_\odot$) & $1.6\pm0.1$ & $6.1\pm0.4$ \\
$M_{\rm CSM}$ ($M_\odot$) & $0.017^{+0.22}_{-0.016}$ & $1.62\pm0.08$ \\
$M_{\rm Ni}$ ($M_\odot$) & $0.044\pm0.002$ & $0.022\pm0.001$ \\
$E_{\rm K}$ ($10^{51}$\,erg) & $2.3^{+0.4}_{-0.3}$ & $4.6^{+0.2}_{-0.4}$ \\
Inner CSM radius $R_0$ (au) & $2.4^{+3.7}_{-1.1}$ & $2.6^{+3.9}_{-1.2}$ \\
Effective $E(B-V)$ (mag) & $<0.01$ & $<0.01$ \\
Additional scatter $\sigma$ (mag) & $0.206^{+0.008}_{-0.007}$ & $0.243^{+0.007}_{-0.006}$ \\
\hline
\end{tabular}
\tablefoot{Weighted posterior medians and central 68\% credible intervals. Distances are fixed, and $M_{\rm Ni}$ is calculated within each joint posterior sample. The fitted attenuations are consistent with zero and are given as 84th-percentile upper limits.}
\end{table}

\section{Additional light-curve fits of SN\,2025mqc}
\label{app:refits}

\begin{table*}[!t]
\caption{Original and additional light-curve fits of SN\,2025mqc}
\label{tab:refits}
\centering
\small
\setlength{\tabcolsep}{4pt}
\begin{tabular}{llcccccccc}
\hline\hline
Model & Change & $\ln Z$ & rms & $M_{\rm Ni}$ & $M_{\rm CSM}$ & $E(B-V)$ & $v_{\rm ch}$ & \multicolumn{2}{c}{$L_{\rm int}/L$ (\%)} \\
 & & & (mag) & ($M_\odot$) & ($M_\odot$) & (mag) & ($10^3$\,km\,s$^{-1}$) & Max. & $+20$\,d \\
\hline
Ni/Co-only & \ldots & 153.5 & 0.269 & $0.036\pm0.003$ & \ldots & $0.49^{+0.04}_{-0.03}$ & $6.6^{+0.5}_{-0.4}$ & \ldots & \ldots \\
Magnetar+Ni & \ldots & 145.4 & 0.256 & $0.051\pm0.004$ & \ldots & $1.21\pm0.02$ & $7.3\pm0.5$ & \ldots & \ldots \\
CSM+Ni, wind & \ldots & 212.8 & 0.202 & $0.049\pm0.004$ & $0.61^{+0.10}_{-0.08}$ & $1.02\pm0.04$ & $4.4\pm0.3$ & 97 & 22 \\
CSM+Ni, free $\alpha$ & \ldots & 210.8 & 0.204 & $0.040^{+0.005}_{-0.006}$ & $0.7\pm0.1$ & $0.91^{+0.05}_{-0.07}$ & $4.9\pm0.4$ & 91 & 14 \\
\hline
Ni/Co-only & $E(B-V)$ prior & 142.6 & 0.282 & $0.058^{+0.007}_{-0.006}$ & \ldots & $0.69\pm0.04$ & $6.9\pm0.5$ & \ldots & \ldots \\
Magnetar+Ni & $E(B-V)$ prior & 123.5 & 0.297 & $0.063^{+0.008}_{-0.006}$ & \ldots & $0.73\pm0.04$ & $8.9^{+0.8}_{-0.6}$ & \ldots & \ldots \\
CSM+Ni, wind & $E(B-V)$ prior & 219.1 & 0.201 & $0.049^{+0.005}_{-0.004}$ & $0.57^{+0.07}_{-0.06}$ & $1.02\pm0.04$ & $4.3^{+0.3}_{-0.2}$ & 97 & 25 \\
Ni/Co-only & $E(B-V)$, $v_{\rm ej}$ priors & 133.8 & 0.289 & $0.066^{+0.008}_{-0.006}$ & \ldots & $0.74\pm0.04$ & $8.1^{+0.6}_{-0.5}$ & \ldots & \ldots \\
Magnetar+Ni & $E(B-V)$, $v_{\rm ej}$ priors & 125.0 & 0.305 & $0.071^{+0.011}_{-0.009}$ & \ldots & $0.80^{+0.05}_{-0.04}$ & $10.2^{+0.8}_{-0.7}$ & \ldots & \ldots \\
CSM+Ni, free $\alpha$ & $\kappa_\gamma=0.03\,{\rm cm^2\,g^{-1}}$ & 211.9 & 0.206 & $0.043\pm0.004$ & $0.63^{+0.08}_{-0.07}$ & $0.94^{+0.04}_{-0.05}$ & $4.6^{+0.4}_{-0.3}$ & 91 & 12 \\
CSM+Ni, free $\alpha$ & $n=10$ & 210.7 & 0.206 & $0.035^{+0.004}_{-0.003}$ & $0.8\pm0.1$ & $0.86^{+0.05}_{-0.04}$ & $5.5^{+0.3}_{-0.4}$ & 86 & 16 \\
\hline
\end{tabular}
\tablefoot{The upper block lists the fits of Sect.~\ref{sec:model}, and the lower block the additional fits. Values are weighted posterior medians and central 68\% credible intervals; the uncertainties of $\ln Z$ are 0.18--0.26. The rms refers to the residuals of the 206 detections from the median of the 128 posterior draws of each fit. $v_{\rm ch}=(10E_{\rm K}/3M_{\rm ej})^{1/2}$ is the characteristic ejecta velocity, and $L_{\rm int}/L$ is the fraction of the luminosity supplied by interaction at $r$-band maximum and at $+20$\,d.}
\end{table*}

Table~\ref{tab:refits} compares the fits of Sect.~\ref{sec:model} with seven additional fits. These use the same photometry, sampler settings, and priors as the original fits, except for the changes listed. The reddening prior is a Gaussian in $\log_{10}N_{\rm H}$ with a width of 0.0435\,dex, which corresponds to $E(B-V)=0.95\pm0.10$\,mag, and the velocity prior is a Gaussian in $v_{\rm ej}$ with a mean of 12,500\,km\,s$^{-1}$ and a standard deviation of 1500\,km\,s$^{-1}$. The fits with $\kappa_\gamma=0.03\,{\rm cm^2\,g^{-1}}$ and with $n=10$ modify the CSM+Ni fit with free $\alpha$ and free attenuation.

The evidence of the magnetar+Ni fits depends on the sampling run, because each run converges to one of two separate solutions. Of two runs with free attenuation and different random seeds, the one with the higher evidence ($\ln Z=145.4$), listed in Table~\ref{tab:refits}, found $B\approx10^{15}$\,G, at the upper bound of the prior, and $E(B-V)=1.21$\,mag, whereas the other ($\ln Z=135.7$) converged to $B\approx2\times10^{13}$\,G and $E(B-V)=0.47$\,mag. Two runs with the reddening prior both found the second solution, with $E(B-V)\approx0.7$\,mag, but gave $\ln Z=123.5$ and 118.3; the table lists the former. The CSM+Ni fit is strongly preferred in all cases, but the evidence difference between the magnetar+Ni fits with and without the velocity prior should not be taken as a precise measure of the effect of that prior. With $n=10$, the posterior of $M_{\rm CSM}$ extends to the upper bound of its prior, $1\,M_\odot$.

\section{Bolometric light curve}
\label{app:pseudobol}

\begin{figure}[!t]
 \centering
 \includegraphics[width=\columnwidth]{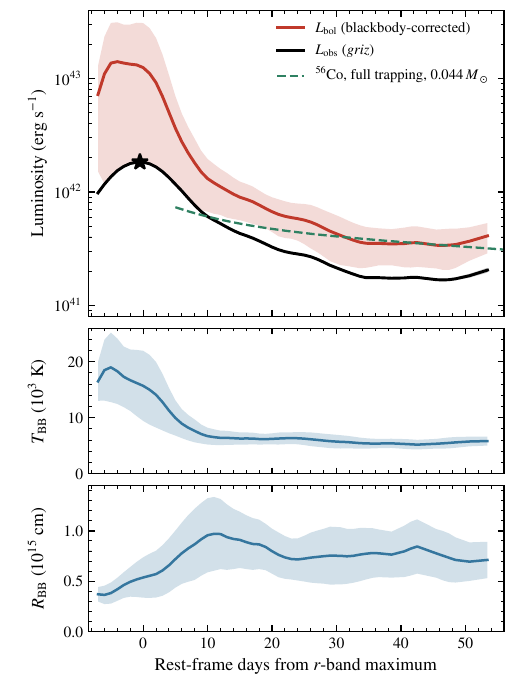}
 \caption{Bolometric light curve of SN\,2025mqc for $E(B-V)=0.95$\,mag and $D=40.9$\,Mpc. Top: $griz$-integrated ($L_{\rm obs}$, black) and blackbody-corrected ($L_{\rm bol}$, red) luminosities with $1\sigma$ bands; the star marks the maximum of $L_{\rm obs}$, and the dashed line is the complete-trapping fit to $L_{\rm bol}$ after $+30$\,d. Middle and bottom: blackbody temperature and radius.}
 \label{fig:pseudobol}
\end{figure}

We corrected the photometry of Sect.~\ref{sec:photometry} for $E(B-V)=0.95$\,mag (CCM89, $R_V=3.1$) and interpolated all bands to common epochs with a two-dimensional Gaussian process in time and wavelength \citep[Mat\'ern-3/2 and squared-exponential kernels;][]{Boone2019Avocado}. The dense $V$, $R$, $I$, and $o$ photometry thus constrains the $i$ and $z$ bands between $+2$ and $+21$\,d, where they were not observed; the first $i$ and $z$ points after this gap are recovered to within 0.04\,mag when excluded from the fit. From the interpolated $griz$ light curves, SuperBol \citep{Nicholl2018SuperBol} gives the luminosity integrated over these bands (4400--9500\,\AA), $L_{\rm obs}$, and a bolometric luminosity, $L_{\rm bol}$, that adds blackbody extrapolations (Fig.~\ref{fig:pseudobol}).

$L_{\rm obs}$ peaks at $(1.84\pm0.05)\times10^{42}$\,erg\,s$^{-1}$ at $t_r=-0.5$\,d, 16.1 rest-frame days after the explosion (Table~\ref{tab:csmni_parameters}). Near maximum, the blackbody temperature is poorly constrained ($16{,}000\pm6000$\,K) and depends strongly on the reddening, so $L_{\rm bol}$ there is uncertain by a factor of several; after $+10$\,d, $T_{\rm BB}=5000$--6500\,K and $L_{\rm bol}\approx2L_{\rm obs}$. Adding only the near-infrared extrapolation (23\%) to the peak $L_{\rm obs}$ gives $M_{\rm Ni}=0.10\,M_\odot$ from the instantaneous heating rate \citep{Arnett1982} and $0.074\,M_\odot$ from the relation of \citet{KhatamiKasen2019} with $\beta=9/8$. A fit to $L_{\rm bol}$ between $+30.6$ and $+53.4$\,d with complete trapping gives $0.044\,M_\odot$, close to the CSM+Ni fit; $\gamma$-ray escape with a deposition fraction of $1-\exp[-(T_0/t)^2]$ \citep{Clocchiatti1997} requires $T_0\gtrsim90$\,d. The peak thus needs about twice the $^{56}$Ni mass of the tail, independently of the reddening: for $E(B-V)=0.85$ and 1.05\,mag, all three masses scale by $\approx0.8$ and 1.3.

\end{appendix}

\end{document}